\documentclass[a4paper,fleqn]{cas-dc}
\usepackage{longtable}
\usepackage{array}
\usepackage{pdflscape}
\usepackage{float}
\usepackage[authoryear]{natbib}
\usepackage{amsmath}
\usepackage{booktabs}
\usepackage{graphicx}
\usepackage{adjustbox}
\usepackage{tikz}
\newcommand{\nSubstantial}{117}
\newcommand{\nSignificant}{129}
\newcommand{\nDeclared}{102}
\newcommand{\nConfirmed}{96}
\newcommand{\nNew}{21}

\newcommand{\nFamilyPairs}{5}
 \newcommand{\nUnconfirmed}{6}

 \newcommand{\nOriginals}{4,680}
\newcommand{\nVersions}{205,465}
\newcommand{\nPairs}{1,113,357}
\newcommand{\nUnrelated}{893,852}

 \newcommand{\sdMax}{10,678}
\newcommand{\sdMaxShare}{1.2}
\newcommand{\sdOriginals}{35}

\newcommand{\sdOriginalsShare}{97}
\newcommand{\sdSizeMin}{0.3}
\newcommand{\sdSizeMax}{14.3}
\newcommand{\sdWorst}{395 of its 406}
 \newcommand{\sfRead}{4,667}
\newcommand{\sfBlock}{13}
\newcommand{\sfBlockPairs}{5,111}

\newcommand{\sfOver}{736}
\newcommand{\sfOverShare}{16}

\newcommand{\sfOverPairsShare}{25}
\newcommand{\sfFull}{37}

\newcommand{\sfFullUnset}{7}
\newcommand{\sfFullPairs}{10,864}
\newcommand{\sfFullPairsMax}{10,674}
\newcommand{\sfFullPairsMaxShare}{98}

\newcommand{\sfMedianWithin}{1}
\newcommand{\sfMedians}{16, 49, 80 and 98}
 
\newcommand{\cMemSsdeep}{2}
\newcommand{\cCmpSSsdeep}{0.1}

\newcommand{\cDigMaxFourB}{263~bytes}
\newcommand{\cDebTlsh}{151}
\newcommand{\cMemTlsh}{287}

\newcommand{\cDigMaxTlsh}{72~bytes}
\newcommand{\cDebTlshA}{33}
\newcommand{\cMemTlshA}{253}

\newcommand{\cTotTlshA}{350}

\newcommand{\cDigMaxTlshA}{70~bytes}

\newcommand{\cDebSdhash}{45}
\newcommand{\cMemSdhash}{499}
\newcommand{\cCmpSSdhash}{15.4}
\newcommand{\cPairsSdhash}{858}
\newcommand{\cTotSdhash}{271}
\newcommand{\cDigMedSdhash}{2.5~kB}
\newcommand{\cDigMaxSdhash}{2.7~MB}

\newcommand{\cCmpSMrsh}{16.9}
\newcommand{\cPairsMrsh}{778}

\newcommand{\cDigMedMrsh}{1,038~bytes}
\newcommand{\cDigMaxMrsh}{4.2~MB}
\newcommand{\cDebLzjd}{5}
\newcommand{\cMemLzjd}{3,589}
\newcommand{\cCmpSLzjd}{0.6}

\newcommand{\cTotLzjd}{2,272}

\newcommand{\cDigMaxLzjd}{5.5~kB}

\newcommand{\cTotFbhash}{4,473}
\newcommand{\cDebFastMin}{127}
\newcommand{\cDebFastMax}{191}
\newcommand{\cTotFastMin}{60}
\newcommand{\cTotFastMax}{90}
\newcommand{\cLargestMiB}{252}
\newcommand{\cThreads}{16}
\newcommand{\cFbMemGiB}{31}
\newcommand{\cFbRatioMin}{50}
\newcommand{\cFbRatioMax}{75}
\newcommand{\coutUnstableListed}{50}
\newcommand{\coutUnstableMinMB}{39}
\newcommand{\coutUnstableLargest}{46}
\newcommand{\coutLargestOriginalMB}{53}

\newcommand{\coutSpread}{5}

\newcommand{\coutDeterminism}{66 answers differed between the three measured runs (FbHash-E); all other answers were identical}
 \newcommand{\fbRerunScore}{11}
\newcommand{\fbSecondPairs}{1,113,357}
\newcommand{\fbSecondSame}{1,113,184}
\newcommand{\fbSecondDuration}{8~h 17~min}
\newcommand{\fbNoScore}{173}
\newcommand{\fbNoScoreBig}{2}
\newcommand{\fbNoScoreBigMB}{209}
\newcommand{\fbNoScoreSmall}{171}
\newcommand{\fbNoScoreSmallKB}{24}
 \newcommand{\sdThreeAuc}{0.938}
\newcommand{\sdThreeAucDiff}{0.043}
\newcommand{\sdThreeAucDiffLo}{0.039}
\newcommand{\sdThreeAucDiffHi}{0.047}

\newcommand{\sdThreeTpr}{0.876}
\newcommand{\sdThreeMrshTpr}{0.844}
\newcommand{\sdThreeRho}{0.823}
\newcommand{\sdThreeMrshRho}{0.815}
\newcommand{\sdThreeMax}{1}
\newcommand{\sdThreeFrag}{0.484}
\newcommand{\sdThreeMrshFrag}{0.425}
\newcommand{\sdThreeBits}{684}
\newcommand{\satRandomFour}{1}
\newcommand{\satScoreThree}{0}
\newcommand{\sdThreeCoverage}{99.8}
 \newcommand{\sdTimeCpu}{Intel Core i7-9800X}
\newcommand{\sdTimeDigThree}{315}
\newcommand{\sdTimeDigFour}{317}
\newcommand{\sdTimeDigDiff}{0.8}

\newcommand{\sdTimeCmpThree}{11.0}
\newcommand{\sdTimeCmpFour}{19.8}
\newcommand{\sdTimeCmpSpeed}{1.8}
\newcommand{\sdTimeMemThree}{169}
\newcommand{\sdTimeMemFour}{500}

\newcommand{\sdTimeSpread}{0.4}
 \newcommand{\tlshVersionsMax}{0.002}
\newcommand{\fourBGain}{0.090}
\newcommand{\fourBLoss}{0.183}

\newcommand{\nSubstRhoFive}{106}
\newcommand{\nSubstRhoTen}{90}
\newcommand{\consNegLow}{-0.28}
\newcommand{\consNegHigh}{-0.21}
\newcommand{\resConsLow}{0.87}
\newcommand{\resConsHigh}{0.95}
\newcommand{\consPosLow}{0.29}
\newcommand{\consPosHigh}{0.35}
\newcommand{\resConsMrshSd}{0.15}
\newcommand{\nOrigContenu}{4,677}
 
\newcommand{\nRealisticDeposited}{25,228}
\newcommand{\nProgramOriginals}{720}
\newcommand{\nProgramWrappers}{2,520}
\newcommand{\nRegenerated}{177,717}
\newcommand{\pctRegenerated}{90}
\newcommand{\regenChecked}{177,717}
\newcommand{\wrappersChecked}{16,200}
 \newcommand{\tprPartitions}{50}
\newcommand{\tprEtendueMax}{0.017}
\newcommand{\tprDemiLargeurMax}{0.002}
 \newcommand{\nPairsMillion}{1.1}
\newcommand{\nUncertain}{40}
\newcommand{\nExactSample}{1,490}
\newcommand{\devFiles}{40}
\newcommand{\devPairs}{780}
\newcommand{\devPairsSdhash}{741}
\newcommand{\fbAuthorsPairs}{17,328}
\newcommand{\noScoreSdhash}{2,441}
\newcommand{\noScoreTlshOld}{1,339}
\newcommand{\noScoreTlsh}{294}
\newcommand{\noScoreFbhash}{173}
\newcommand{\mainCpu}{Intel Xeon Gold 6240}
\newcommand{\mainKernel}{Linux 5.15}
\newcommand{\simFalseAlarm}{2.7}
\newcommand{\simFamilyError}{1.0}
\newcommand{\nToolPairs}{55}
\newcommand{\nTruths}{5}
\newcommand{\nComparisons}{275}
\newcommand{\nPilotOriginals}{4,456}
\newcommand{\provAucFbhash}{0.963}
\newcommand{\provAucMrsh}{0.925}
\newcommand{\provAucLzjd}{0.913}
\newcommand{\provAucSdhash}{0.895}
\newcommand{\provAucMidLow}{0.862}
\newcommand{\provAucMidHigh}{0.869}
\newcommand{\provAucLastLow}{0.772}
\newcommand{\provAucLastHigh}{0.773}
\newcommand{\bytesRhoMrsh}{0.815}
\newcommand{\bytesRhoFbhashC}{0.755}
\newcommand{\bytesRhoFbhashR}{0.762}
\newcommand{\bytesRhoMidLow}{0.636}
\newcommand{\bytesRhoMidHigh}{0.637}
\newcommand{\bytesRhoLastLow}{0.453}
\newcommand{\bytesRhoLastHigh}{0.571}
\newcommand{\tauCrossLow}{0.170}
\newcommand{\tauCrossHigh}{0.207}
\newcommand{\tauSame}{1.000}
\newcommand{\famSynthLow}{0.41}
\newcommand{\famSynthHigh}{0.91}
\newcommand{\famRealLow}{0.40}
\newcommand{\famRealHigh}{0.51}
\newcommand{\mrshFragOne}{0.43}
\newcommand{\mrshFragTen}{0.84}
\newcommand{\mrshEmbed}{1.00}
\newcommand{\noiseResistLow}{0.997}
\newcommand{\noiseResistHigh}{1.000}
\newcommand{\noiseMrsh}{0.018}
\newcommand{\noiseSsdeep}{0.027}
\newcommand{\noiseFiveLow}{0.97}
\newcommand{\noiseFiveHigh}{0.99}
\newcommand{\noiseFiveFbhash}{0.986}
\newcommand{\officeEditLow}{0.39}
\newcommand{\officeEditHigh}{0.67}
\newcommand{\libreSaveLow}{0.03}
\newcommand{\libreSaveHigh}{0.33}
\newcommand{\imagesMax}{0.03}
\newcommand{\fragAucFbhash}{0.950}
\newcommand{\fragTprFbhash}{0.7}
\newcommand{\thrFbhash}{49}
\newcommand{\thrSsdeep}{32}
\newcommand{\thrLzjd}{24}
\newcommand{\thrMrsh}{7}
\newcommand{\thrTlsh}{86}
\newcommand{\tprMrsh}{0.844}
\newcommand{\tprFbhash}{0.702}
\newcommand{\tprFourB}{0.647}
\newcommand{\tprTlsh}{0.410}
\newcommand{\tprLzjdSsdeep}{0.54}
\newcommand{\foldOne}{233,689}
\newcommand{\foldTwo}{213,954}
\newcommand{\pilotSdhashShare}{0.6}
\newcommand{\sensBPairs}{315}
\newcommand{\sensBMaxChange}{0.0001}
\newcommand{\napierFbhash}{0.968}
\newcommand{\govdocsFbhash}{0.955}
\newcommand{\timeOriginals}{234}
\newcommand{\timeFiles}{10,505}
\newcommand{\timePairs}{13,186}
\newcommand{\timeGB}{12}
\newcommand{\timeShare}{5}
\newcommand{\timeCores}{16}
\newcommand{\timeRamGiB}{62.8}
\newcommand{\timeCpu}{AMD EPYC 7413}
 
\begin{document}
\let\WriteBookmarks\relax
\def\floatpagepagefraction{1}
\def\textpagefraction{.001}
\emergencystretch=1.5em
\shorttitle{Version, fragment or shared content?}
\shortauthors{T. Gernot}

\title [mode = title]{Version, fragment or shared content? Approximate matching tools judged against five forensic ground truths}

\author[1]{Tanguy Gernot}[orcid=0000-0002-0759-9605]
\cormark[1]
\ead{tanguy.gernot@cnrs.fr}
\credit{Conceptualization, Methodology, Software, Validation, Formal analysis, Investigation, Data curation, Writing -- original draft, Writing -- review and editing, Visualization}

\affiliation[1]{organization={Universit\'e Caen Normandie, ENSICAEN, CNRS, Normandie Univ, GREYC UMR 6072},
            addressline={F-14000 Caen},
            country={France}}

\cortext[1]{Corresponding author}

\begin{abstract}
Approximate matching tools are usually ranked as if similarity were a single notion. An
examiner asks different questions: is this file a version of that one, does this fragment
come from that file, do these documents share content? We measured eleven implementations and
configurations of ssdeep, TLSH, sdhash, mrsh-v2, LZJD and FbHash-E on \nOriginals{} originals
drawn from govdocs1 and NapierOne, \nVersions{} generated versions and \nPairs{} pairs, judged
by five ground truths: same lineage, direct descent, byte containment, byte resemblance and
content containment. Protocol, analysis code and decision criterion were deposited before
the dataset was generated. The ranking depends on the question: we found
\nSubstantial{} substantial pairwise inversions, all but one between a provenance truth and a
byte or content truth, and \nConfirmed{} of the \nDeclared{} inversions observed on a pilot
were reproduced on new files. FbHash-E ranks first for provenance (AUC \provAucFbhash) and mrsh-v2 for
shared bytes (Spearman \bytesRhoMrsh); LZJD and TLSH rank above ssdeep for provenance and below it
for bytes. At a false-positive rate of $10^{-3}$, only mrsh-v2 among the eleven detects small
fragments and files embedded in larger ones, while FbHash-E, LZJD and TLSH resist random
noise that defeats mrsh-v2 and ssdeep. Every tool misses about half of the office documents
that were edited and saved again, and sdhash 4.0, unlike its stable version 3.4, gives its
maximum score to \sdMaxShare\% of the unrelated pairs. A tool should
be chosen for the examiner's question, and an evaluation should state
which question it answers.
\end{abstract}


\maketitle

\section{Introduction}

Approximate matching tools compute a compact digest of a file and a score between two
digests. In an investigation they serve to find versions of a known document, to attribute a
carved fragment to the file it came from, or to group files that share content. A tool
answers with one number, and an evaluation usually reports one ranking. The examiner's
questions, however, are distinct. A file and its edited version share a lineage. A fragment is
contained in its source but resembles it little. Two office documents may share their text
and, once compressed, few of their bytes.

This article asks whether the relative order of the tools changes with the question, that is,
with the ground truth used to judge them (Q1). It also reports how each tool behaves per
mutation (Q2), what it detects at low false-positive rates (Q3), what it costs (Q4) and how
far the campaign can be replayed (Q5). Three choices shape the study.

First, every pair is judged by ground truths defined in advance, each tied to an examiner's
question: same lineage and direct descent (provenance), byte containment and byte
resemblance (bytes), and content containment (bytes of the decompressed content). The
provenance truths are the lineage constructed by the dataset generator. The byte truths are
computed by content-defined chunking on every pair and checked against an exact measure on a
sample.

Second, the dataset is built from real files of govdocs1 and NapierOne, with synthetic and
realistic mutations, at a scale where intervals are narrow: \nOriginals{} originals and \nPairsMillion{}
million pairs. Uncertainty is computed by a bootstrap over originals, which respects the
dependence between the pairs that share an original.

Third, the study was preregistered. The protocol, the generator, the benchmark, the analysis
code, the decision criterion for Q1 and predictions taken from a pilot were deposited on
Zenodo before the dataset was generated \citep{prereg}. Every departure from the deposit is
listed in Section~\ref{sec:deviations}.

The contributions are (i) a specification of five ground truths for approximate matching and
a generator that produces them; (ii) a measurement of eleven tools on \nPairsMillion{} million pairs with a
decision criterion fixed in advance; (iii) the finding that provenance and byte truths rank
the tools differently, reproduced from a pilot on independent files; and (iv) per-mutation
and low false-positive results that an examiner can use to choose a tool.

\section{Background}

\paragraph{Tools}
ssdeep cuts the input into pieces at positions that depend on the bytes just read, hashes
each piece into one character of a signature, and compares two signatures by an edit distance
\citep{kornblum2006}.
\citet{jakobs2022} documented inconsistencies and errors in its implementation and
published modified versions. One of them no longer keeps the higher of the scores obtained
with two block sizes, because the authors expect this choice to produce more false positives. TLSH is a
locality-sensitive hash; it returns a distance between two digests rather than a similarity
\citep{oliver2013}. sdhash selects features by a statistical approach and packs them into
Bloom filters \citep{roussev2010,roussev2011}. mrsh-v2 was proposed by
\citet{breitinger2013mrsh}, and LZJD, the Lempel-Ziv Jaccard distance, by \citet{raff2017}.
FbHash represents a document by the frequencies of its 7-byte chunks, weighted by term
frequency and inverse document frequency, and compares two documents by cosine similarity
\citep{chang2019}; FbHash-E is a version based on Bloom filters, with a lower memory footprint and a faster
computation \citep{singh2022}. \citet{martinperez2021} proposed a classification of
similarity digest algorithms and of the attacks against them.

\paragraph{Evaluations}
\citet{roussev2011} compared ssdeep and sdhash, first in controlled tests, then on real
files. FRASH groups its tests into two classes, \emph{efficiency} and
\emph{sensitivity and robustness}, and was first applied to ssdeep and sdhash
\citep{breitinger2013frash}. FRASHER, its successor, adds test cases; it measures among other
things run time, the detection of fragments and the robustness to obfuscation \citep{gobel2022}. NIST defined
the terminology of approximate matching, including resemblance and containment
\citep{nist800168}. Other evaluations studied detection error trade-offs
\citep{breitinger2014det}, compiled executables \citep{pagani2018,jakobs2025}, malware
detection and family clustering \citep{botacin2021}, Android malware over time
\citep{fleming2024}, and the effect of excluding blocks common to many files
\citep{moia2020}. \citet{fuchs2023} described a practical attack on TLSH, and
\citet{huici2025} a system for approximate similarity search in large collections of
digests; the present study compares pairs and does not address search. It keeps the
tools and the data fixed and changes only the question, that is, the ground truth against
which the scores are judged.

\section{Ground truths}
\label{sec:truths}

A pair $(A, B)$ has a relation: \emph{version} ($A$ is an original, $B$ one of its versions),
\emph{siblings} (two versions of the same original) or \emph{unrelated} (two distinct
originals). Table~\ref{tab:questions} gives the five truths and the question each one models.

\begin{table*}[!htbp]
\centering
\caption{Ground truths and the examiner's questions they model.}
\label{tab:questions}
\small
\begin{tabular}{p{0.32\linewidth}p{0.18\linewidth}p{0.42\linewidth}}
\toprule
Question & Truth & Definition \\
\midrule
Is this file a version of that one? & Same lineage & both descend from the same original (versions and siblings are positives) \\
Was $B$ derived from $A$? & Direct descent & $B$ is $A$ after one mutation (siblings are not judged) \\
Does this fragment come from that file? & Byte containment & shared bytes over the smaller file \\
Do these files share bytes? & Byte resemblance & shared bytes over the union (Jaccard) \\
Do these documents share content? & Content containment & byte containment of the decompressed contents \\
\bottomrule
\end{tabular}
\end{table*}

\paragraph{Provenance}
Same lineage and direct descent are boolean truths taken from the lineage that the generator
constructs. Two distinct originals of the corpus are assumed unrelated. This is a declared
assumption, not a measured fact: govdocs1 contains related documents. Exact duplicates and
unrelated pairs whose byte containment is at least 0.5 are flagged as uncertain negatives
before measurement and are not judged for provenance (\nUncertain{} pairs; no exact duplicate was
found). A sensitivity analysis removes the unrelated pairs whose byte containment is at
least 0.25 (Section~\ref{sec:sensitivity}).

\paragraph{Bytes}
Each file is cut into content-defined chunks by a Gear rolling hash (target mean size 256
bytes, minimum 64, maximum 4,096). A chunk is identified by its 128-bit BLAKE2b digest, and a
file is the set of its chunks. With $c$ the total length of the chunks present in both files
and $|A|$, $|B|$ the total lengths of the distinct chunks of each file,
\begin{gather}
\text{containment} = \max\left(c/|A|,\; c/|B|\right), \\
\text{resemblance} = c/\left(|A| + |B| - c\right).
\end{gather}
Changing one byte loses the chunk that holds it: the measure is a lower bound on the shared
content, the same for every pair and every tool. It is computed on all pairs. An exact
measure, based on 32-byte sequences verified byte by byte and excluding low-entropy and
repeated sequences, is computed on a declared sample of \nExactSample{} pairs to estimate the bias of
the chunk-based truth (Section~\ref{sec:sensitivity}).

\paragraph{Content}
ZIP archives and the office formats built on them (members decompressed and sorted by name),
PDF (Flate streams decompressed) and gzip are interpreted; any other file is its own
content. Content containment is the byte containment of the two contents. Pairs with
unreadable or encrypted content are not judged; the content truth judges pairs of
\nOrigContenu{} of the \nOriginals{} originals. OLE formats are not interpreted and images
are not decoded.

\paragraph{Truths by construction}
The synthetic manipulations and a few realistic mutations record which byte ranges of the
original they copy unchanged into the version. For these mutations, the containment and the
resemblance \emph{by construction} apply the two formulas above to the copied ranges of at
least 32 bytes and to the file sizes. They need no search for shared bytes, are defined for related
pairs only, and are reported in addition to the five truths (Section~\ref{sec:results} and
supplementary material).

The five truths do not judge the same pairs (Table~\ref{tab:dataset}), so each ranking is
specific to its task. A sensitivity analysis restricts all of them to the pairs judged by all
five.

\section{Dataset}
\label{sec:dataset}

\paragraph{Originals}
We drew 180 originals for each of 17 extensions of govdocs1 \citep{garfinkel2009} (pdf, html,
jpg, txt, doc, xls, ppt, gif, xml, ps, csv, gz, png, eps, rtf, swf and pps) and each of
9 extensions of NapierOne \citep{davies2022}: docx, xlsx, pptx, ods, epub, exe, dll, so and
apk. Only the base categories of NapierOne were used, since its variants of the same files
would create links between originals that the generator does not know of. Originals are
between 4~KiB and 64~MiB, and the originals of the pilot are excluded. With the same number
of originals, every extension weighs the same: the overall ranking does not reproduce the
proportions of govdocs1 and does not claim to.

\paragraph{Mutations}
Each original receives every applicable mutation at every level, in three families: a control
(exact copy); synthetic byte-level manipulations of the kind used by FRASH and FRASHER
(truncation at the start or at the end, a fragment kept at a random position, random noise,
insertion and deletion of random blocks, random bytes prepended or appended, embedding in
other real files, block permutation); and realistic mutations (text edits, office edits,
office metadata only, package recompression, re-saving in LibreOffice, incremental PDF
update, JPEG comment and EXIF dates, image recompression, resizing and cropping, gzip and ZIP
wrapping). A mutation that does not apply to a file, or that yields fewer than 64 bytes,
produces no version; these cases are counted in the supplementary material. Each original
contributes up to three sibling pairs and 220 draws of an unrelated original, half of them of
the same format nature as read from the content (OOXML, ODF, other ZIP, PDF, JPEG, PNG, GIF,
OLE, gzip, text or other binary), without duplicate pairs. Table~\ref{tab:dataset} gives the counts.

\begin{table}[!htbp]
\centering
\caption{Main dataset.}
\label{tab:dataset}
\small
\adjustbox{max width=\linewidth}{\begin{tabular}{lr}
\toprule
Eligible corpus files & 939,059 \\
Originals drawn & 4,680 \\
Versions generated & 205,465 \\
\midrule
Pairs: original--version & 205,465 \\
Pairs: siblings & 14,040 \\
Pairs: unrelated & 893,852 \\
\quad of which flagged near-duplicates & 40 \\
\midrule
Judged pairs: same lineage (219,505 positive, 893,812 negative) & 1,113,317 \\
Judged pairs: direct descent (205,465 positive, 893,812 negative) & 1,099,277 \\
Judged pairs: byte containment & 1,113,357 \\
Judged pairs: byte resemblance & 1,113,357 \\
Judged pairs: content containment & 1,082,533 \\
\bottomrule
\end{tabular}
 }
\end{table}

\section{Tools and measurement}
\label{sec:tools}

Eleven implementations and configurations were measured, each in its default configuration
and built from pinned sources (Table~\ref{tab:tools}). Several versions of ssdeep and TLSH are
included on purpose: they are what practitioners install, and they show whether the version
matters. The eleven configurations are therefore not eleven independent algorithm families, and
Section~\ref{sec:q1} also reports the inversions between families. The two ssdeeper variants are the branches
\texttt{ssdeep-\allowbreak refactored-\allowbreak djb2-\allowbreak nomax} and \texttt{ssdeep-\allowbreak refactored-\allowbreak 4b-\allowbreak djb2-\allowbreak nocommonsub} of
the code published with \citet{jakobs2022}; they are called nomax and 4b below. Both are
refactored implementations with a rolling djb2 hash. nomax always compares the signatures
of the smaller block size instead of keeping the maximum of two scores. 4b raises the
trigger progression constant from 2 to 4, which lengthens the signatures, and compares two
digests even when they share no run of seven characters.

\begin{table}[!htbp]
\centering
\caption{Tools.}
\label{tab:tools}
\footnotesize
\begin{tabular}{@{}>{\raggedright\arraybackslash}p{0.19\linewidth}>{\raggedright\arraybackslash}p{0.29\linewidth}>{\raggedright\arraybackslash}p{0.42\linewidth}@{}}
\toprule
Tool & Version & Source \\
\midrule
ssdeep & 2.14.1 and 2.13 & official releases \citep{kornblum2006,kornblum2017} \\
ssdeeper nomax, ssdeeper 4b & two published branches & variants of ssdeep 2.14.1 \citep{jakobs2022,jakobs2022code} \\
TLSH & 5.0.0 (pre-release), 3.4.0 and 3.4.4 (Debian 12) & tagged versions \citep{oliver2013,trendmicro2026} \\
sdhash & 4.0 (and 3.4, Section~\ref{sec:sdhash34}) & official source \citep{roussev2010,roussev2013} \\
mrsh-v2 & author's code, commit 11f4846 & \citet{breitinger2013mrsh,breitinger2020} \\
LZJD & author's C++ code, commit ea949b8 & \citet{raff2017,raff2017code} \\
FbHash-E & authors' code, commit cb4a0dea & \citet{singh2022,singh2022code} \\
\bottomrule
\end{tabular}
\end{table}

In this article, sdhash means version 4.0, the version that was preregistered and measured
with the other tools; version 3.4 is named whenever it is meant (Section~\ref{sec:sdhash34}).

The measurement instrument is the benchmark of GRAVITY, a digital investigation platform
developed in our laboratory, in its portable edition, deposited with the protocol
\citep{prereg}. It ran on a shared server of the laboratory (\mainCpu, \mainKernel),
and none of its times is used: costs are measured in a separate campaign. Each tool
computes the digests of all files, then compares all pairs in one process, and the raw score
of every pair is kept. The comparators were checked on a development set of \devFiles{} files (\devPairs{} pairs, \devPairsSdhash{} for sdhash): for ssdeep,
TLSH, mrsh-v2, sdhash and LZJD they return exactly the scores of the tool's own comparison
command, and two runs give the same digests. FbHash-E is run from its authors' compiled
code through a batch driver, checked equal to their comparator on the \fbAuthorsPairs{} pairs of
their test data. Before any analysis, the share of pairs with a score was checked for
every tool, as preregistered: it is at least 0.997  (sdhash has no
score for \noScoreSdhash{} pairs, the two TLSH 3.4 versions for \noScoreTlshOld, TLSH 5.0.0 for \noScoreTlsh{} and FbHash-E
for \noScoreFbhash; the other tools score every pair).

\section{Analysis}
\label{sec:analysis}

\paragraph{Measures}
For the boolean truths, the area under the ROC curve (AUC) is the primary measure and the
average precision is reported in the supplementary material. For the other truths, the
measure is Spearman's correlation between the tool's score and the truth. A judged pair
without a score receives the lowest score (ranking (i), primary). Ranking (ii) keeps only the
pairs scored by all tools.

\paragraph{Uncertainty}
Pairs are not independent: all versions of an original share its content, and an original
appears in many unrelated pairs. Intervals are therefore computed by a bootstrap over
originals with 1,000 resamples. Originals are drawn with replacement; a version or sibling
pair is weighted by the multiplicity of its original, and an unrelated pair by the product
of the multiplicities of its two originals, in the spirit of the pigeonhole bootstrap for crossed
data \citep{owen2007}. Every resample serves all the tools at once, so that the difference
between two tools is computed on the same draws; its p-value, two-sided, comes from the
bootstrap standard error. Simulated campaigns gave \simFalseAlarm\% false alarms at the 5\% level with
this procedure, and a family-wise error of \simFamilyError\% once Holm's correction is applied.

\paragraph{Primary criterion}
Two tools $X$ and $Y$ are \emph{inverted} between two truths when the difference $X - Y$ is
significant under each truth and changes sign from one truth to the other. The inversion is
\emph{substantial} when $|X - Y|$ reaches 0.01 under both truths. Holm's correction is applied once, to the comparisons of the five
truths (\nToolPairs{} pairs of tools under \nTruths{} truths, \nComparisons{} comparisons), with $\alpha = 0.05$. The answer
to Q1 is yes when ranking (i) contains at least one substantial inversion. The threshold of
0.01 is a screening threshold fixed in advance, the same number for the AUC and for
Spearman's correlation by convention.

\paragraph{Predictions}
The substantial inversions of a pilot on the t5 corpus \citep{roussev2011} were declared in
the deposit. The pilot has \nPilotOriginals{} originals, none in common with the main dataset. A
prediction is confirmed if the same pair of tools shows a substantial inversion between the
same two truths, in the same direction under each. The confirmation rate is descriptive.

\paragraph{Secondary analyses}
The detection rate (true-positive rate, TPR) is reported at a threshold calibrated by two-fold cross-validation
over originals: the threshold that gives the target false-positive rate (FPR) on the
unrelated pairs of one fold is applied to the other fold, and conversely. An unrelated pair
whose two originals fall in different folds belongs to neither. A rate is reported only if
at least 100 false positives are expected in each fold. Results per mutation use the
threshold that gives an FPR of $10^{-3}$ on all unrelated pairs. Five sensitivity analyses
are described in Section~\ref{sec:sensitivity}.

\section{Results}
\label{sec:results}

\subsection{Rankings}

\begin{figure*}[!htbp]
\centering
\adjustbox{max width=\linewidth}{\begin{tikzpicture}[font=\footnotesize]
\node[align=center, text width=2.3cm] at (0.00,0.75) {Same lineage};
\draw[gray!40] (0.00,-0.28) -- (0.00,-5.48);
\node[align=center, text width=2.3cm] at (2.60,0.75) {Direct descent};
\draw[gray!40] (2.60,-0.28) -- (2.60,-5.48);
\node[align=center, text width=2.3cm] at (5.20,0.75) {Byte containment};
\draw[gray!40] (5.20,-0.28) -- (5.20,-5.48);
\node[align=center, text width=2.3cm] at (7.80,0.75) {Byte resemblance};
\draw[gray!40] (7.80,-0.28) -- (7.80,-5.48);
\node[align=center, text width=2.3cm] at (10.40,0.75) {Content containment};
\draw[gray!40] (10.40,-0.28) -- (10.40,-5.48);
\draw[densely dotted] (0.00,-4.80) -- (2.60,-4.80) -- (5.20,-1.92) -- (7.80,-1.92) -- (10.40,-1.92);
\fill (0.00,-4.80) circle (1.3pt);
\fill (2.60,-4.80) circle (1.3pt);
\fill (5.20,-1.92) circle (1.3pt);
\fill (7.80,-1.92) circle (1.3pt);
\fill (10.40,-1.92) circle (1.3pt);
\node[anchor=east] at (-0.15,-4.80) {10. ssdeep 2.14.1};
\node[anchor=west] at (10.55,-1.92) {4. ssdeep 2.14.1};
\draw[densely dotted] (0.00,-5.28) -- (2.60,-5.28) -- (5.20,-2.40) -- (7.80,-2.40) -- (10.40,-2.40);
\fill (0.00,-5.28) circle (1.3pt);
\fill (2.60,-5.28) circle (1.3pt);
\fill (5.20,-2.40) circle (1.3pt);
\fill (7.80,-2.40) circle (1.3pt);
\fill (10.40,-2.40) circle (1.3pt);
\node[anchor=east] at (-0.15,-5.28) {11. ssdeep 2.13};
\node[anchor=west] at (10.55,-2.40) {5. ssdeep 2.13};
\draw[densely dotted] (0.00,-4.32) -- (2.60,-4.32) -- (5.20,-1.44) -- (7.80,-1.44) -- (10.40,-1.44);
\fill (0.00,-4.32) circle (1.3pt);
\fill (2.60,-4.32) circle (1.3pt);
\fill (5.20,-1.44) circle (1.3pt);
\fill (7.80,-1.44) circle (1.3pt);
\fill (10.40,-1.44) circle (1.3pt);
\node[anchor=east] at (-0.15,-4.32) {9. ssdeeper nomax};
\node[anchor=west] at (10.55,-1.44) {3. ssdeeper nomax};
\draw[densely dotted] (0.00,-3.84) -- (2.60,-3.84) -- (5.20,-5.28) -- (7.80,-5.28) -- (10.40,-5.28);
\fill (0.00,-3.84) circle (1.3pt);
\fill (2.60,-3.84) circle (1.3pt);
\fill (5.20,-5.28) circle (1.3pt);
\fill (7.80,-5.28) circle (1.3pt);
\fill (10.40,-5.28) circle (1.3pt);
\node[anchor=east] at (-0.15,-3.84) {8. ssdeeper 4b};
\node[anchor=west] at (10.55,-5.28) {11. ssdeeper 4b};
\draw[dashed] (0.00,-2.40) -- (2.60,-2.40) -- (5.20,-4.80) -- (7.80,-4.80) -- (10.40,-4.80);
\fill (0.00,-2.40) circle (1.3pt);
\fill (2.60,-2.40) circle (1.3pt);
\fill (5.20,-4.80) circle (1.3pt);
\fill (7.80,-4.80) circle (1.3pt);
\fill (10.40,-4.80) circle (1.3pt);
\node[anchor=east] at (-0.15,-2.40) {5. TLSH 5.0.0};
\node[anchor=west] at (10.55,-4.80) {10. TLSH 5.0.0};
\draw[dashed] (0.00,-2.88) -- (2.60,-2.88) -- (5.20,-3.84) -- (7.80,-3.84) -- (10.40,-3.84);
\fill (0.00,-2.88) circle (1.3pt);
\fill (2.60,-2.88) circle (1.3pt);
\fill (5.20,-3.84) circle (1.3pt);
\fill (7.80,-3.84) circle (1.3pt);
\fill (10.40,-3.84) circle (1.3pt);
\node[anchor=east] at (-0.15,-2.88) {6. TLSH 3.4.0};
\node[anchor=west] at (10.55,-3.84) {8. TLSH 3.4.0};
\draw[dashed] (0.00,-3.36) -- (2.60,-3.36) -- (5.20,-4.32) -- (7.80,-4.32) -- (10.40,-4.32);
\fill (0.00,-3.36) circle (1.3pt);
\fill (2.60,-3.36) circle (1.3pt);
\fill (5.20,-4.32) circle (1.3pt);
\fill (7.80,-4.32) circle (1.3pt);
\fill (10.40,-4.32) circle (1.3pt);
\node[anchor=east] at (-0.15,-3.36) {7. TLSH 3.4.4};
\node[anchor=west] at (10.55,-4.32) {9. TLSH 3.4.4};
\draw[dash dot] (0.00,-1.92) -- (2.60,-1.92) -- (5.20,-2.88) -- (7.80,-2.88) -- (10.40,-3.36);
\fill (0.00,-1.92) circle (1.3pt);
\fill (2.60,-1.92) circle (1.3pt);
\fill (5.20,-2.88) circle (1.3pt);
\fill (7.80,-2.88) circle (1.3pt);
\fill (10.40,-3.36) circle (1.3pt);
\node[anchor=east] at (-0.15,-1.92) {4. sdhash 4.0};
\node[anchor=west] at (10.55,-3.36) {7. sdhash 4.0};
\draw[solid, very thick] (0.00,-0.96) -- (2.60,-0.96) -- (5.20,-0.48) -- (7.80,-0.48) -- (10.40,-0.48);
\fill (0.00,-0.96) circle (1.3pt);
\fill (2.60,-0.96) circle (1.3pt);
\fill (5.20,-0.48) circle (1.3pt);
\fill (7.80,-0.48) circle (1.3pt);
\fill (10.40,-0.48) circle (1.3pt);
\node[anchor=east] at (-0.15,-0.96) {2. mrsh-v2};
\node[anchor=west] at (10.55,-0.48) {1. mrsh-v2};
\draw[dash dot dot] (0.00,-1.44) -- (2.60,-1.44) -- (5.20,-3.36) -- (7.80,-3.36) -- (10.40,-2.88);
\fill (0.00,-1.44) circle (1.3pt);
\fill (2.60,-1.44) circle (1.3pt);
\fill (5.20,-3.36) circle (1.3pt);
\fill (7.80,-3.36) circle (1.3pt);
\fill (10.40,-2.88) circle (1.3pt);
\node[anchor=east] at (-0.15,-1.44) {3. LZJD};
\node[anchor=west] at (10.55,-2.88) {6. LZJD};
\draw[solid, thick] (0.00,-0.48) -- (2.60,-0.48) -- (5.20,-0.96) -- (7.80,-0.96) -- (10.40,-0.96);
\fill (0.00,-0.48) circle (1.3pt);
\fill (2.60,-0.48) circle (1.3pt);
\fill (5.20,-0.96) circle (1.3pt);
\fill (7.80,-0.96) circle (1.3pt);
\fill (10.40,-0.96) circle (1.3pt);
\node[anchor=east] at (-0.15,-0.48) {1. FbHash-E};
\node[anchor=west] at (10.55,-0.96) {2. FbHash-E};
\end{tikzpicture}
 }
\caption{Position of each of the eleven tools under each truth. Line styles group the tools by
algorithm: ssdeep and its variants (dotted), TLSH (dashed), sdhash (dash-dotted), mrsh-v2
(very thick), LZJD (dash-dot-dotted), FbHash-E (thick).}
\label{fig:ranks}
\end{figure*}
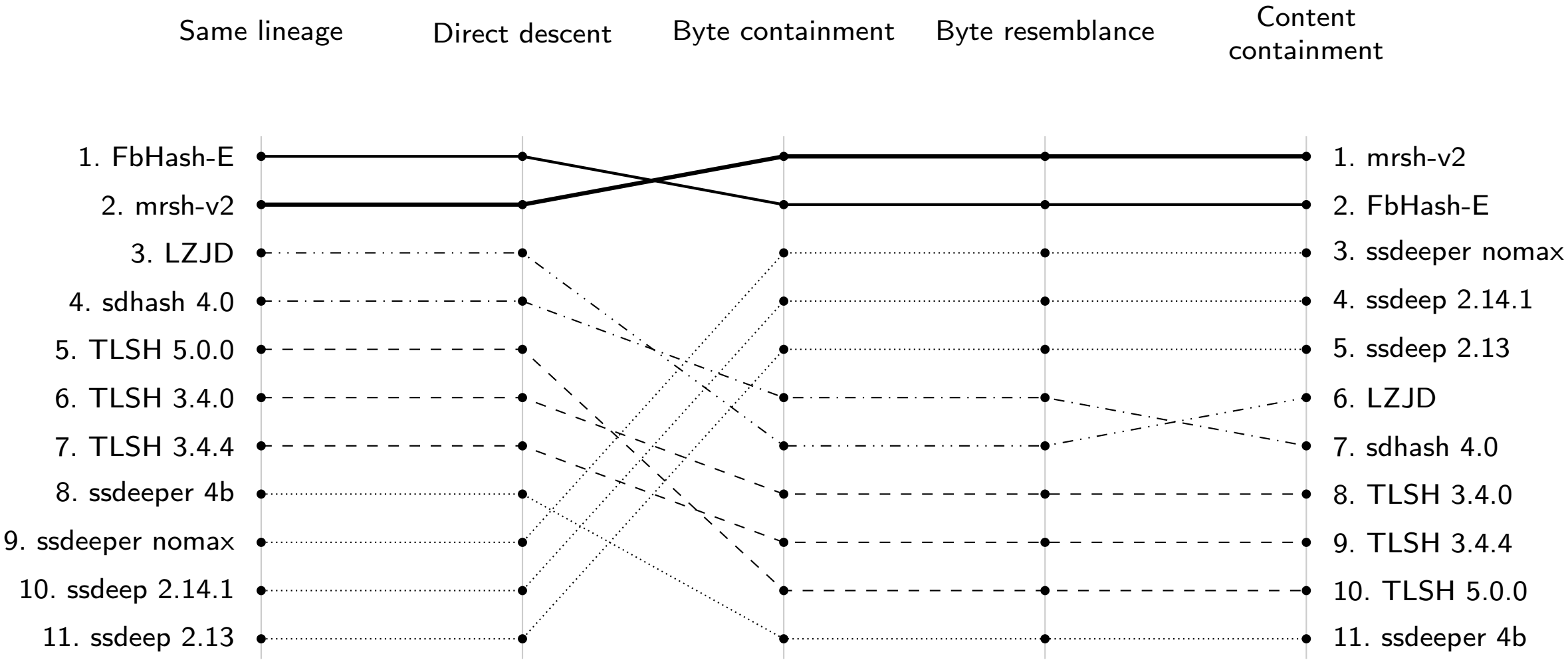

Table~\ref{tab:main} gives the measure of each tool under each truth, and
Figure~\ref{fig:ranks} the ranks. The 95\% intervals are narrow: their half-width is at most
0.013  for every tool and truth (supplementary material).

\begin{table*}[!htbp]
\centering
\caption{Measure of each tool under each truth (rank in parentheses), ranking (i), and
detection rate for same lineage at a false-positive rate of $10^{-3}$ (threshold calibrated
by two-fold cross-validation).}
\label{tab:main}
\small
\adjustbox{max width=\linewidth}{\begin{tabular}{lcccccc}
\toprule
 & \multicolumn{2}{c}{Provenance (AUC)} & \multicolumn{3}{c}{Bytes and content (Spearman $\rho$)} & TPR at \\
\cmidrule(lr){2-3}\cmidrule(lr){4-6}
Tool & Same lineage & Direct descent & Byte containment & Byte resemblance & Content containment & FPR $10^{-3}$ \\
\midrule
FbHash-E & 0.963 (1) & 0.966 (1) & 0.755 (2) & 0.762 (2) & 0.631 (2) & 0.702 \\
mrsh-v2 & 0.925 (2) & 0.930 (2) & 0.815 (1) & 0.815 (1) & 0.675 (1) & 0.844 \\
LZJD & 0.913 (3) & 0.919 (3) & 0.534 (7) & 0.556 (7) & 0.520 (6) & 0.543 \\
sdhash 4.0 & 0.895 (4) & 0.902 (4) & 0.571 (6) & 0.569 (6) & 0.446 (7) & 0.000 \\
TLSH 5.0.0 & 0.869 (5) & 0.875 (5) & 0.473 (10) & 0.503 (10) & 0.434 (10) & 0.410 \\
TLSH 3.4.0 & 0.867 (6) & 0.874 (6) & 0.474 (8) & 0.503 (8) & 0.435 (8) & 0.410 \\
TLSH 3.4.4 & 0.867 (7) & 0.874 (7) & 0.474 (9) & 0.503 (9) & 0.435 (9) & 0.410 \\
ssdeeper 4b & 0.862 (8) & 0.870 (8) & 0.453 (11) & 0.481 (11) & 0.394 (11) & 0.647 \\
ssdeeper nomax & 0.773 (9) & 0.782 (9) & 0.637 (3) & 0.670 (3) & 0.543 (3) & 0.547 \\
ssdeep 2.14.1 & 0.772 (10) & 0.781 (10) & 0.636 (4) & 0.670 (4) & 0.543 (4) & 0.539 \\
ssdeep 2.13 & 0.772 (11) & 0.781 (11) & 0.636 (5) & 0.670 (5) & 0.543 (5) & 0.539 \\
\bottomrule
\end{tabular}
 }
\end{table*}

For provenance, FbHash-E comes first (AUC \provAucFbhash), followed by mrsh-v2 (\provAucMrsh), LZJD (\provAucLzjd)
and sdhash (\provAucSdhash). The TLSH versions and ssdeeper 4b follow (\provAucMidLow{} to \provAucMidHigh), and the other
ssdeep versions come last (\provAucLastLow{} to \provAucLastHigh). Direct descent gives the same order. For bytes,
mrsh-v2 comes first (Spearman's correlation \bytesRhoMrsh{} for containment and for resemblance),
FbHash-E second (\bytesRhoFbhashC{} and \bytesRhoFbhashR), and ssdeep 2.14.1, 2.13 and ssdeeper nomax third to fifth
(\bytesRhoMidLow{} to \bytesRhoMidHigh{} for containment). sdhash, LZJD, TLSH and ssdeeper 4b come last (\bytesRhoLastLow{} to
\bytesRhoLastHigh). Content containment gives nearly the same order as byte containment.

Under the truths by construction, the opposition is sharper (supplementary material): TLSH, FbHash-E and
LZJD correlate negatively with the containment by construction ($\consNegLow$ to
$\consNegHigh$) and positively with the resemblance by construction (\resConsLow{} to
\resConsHigh), while mrsh-v2 and sdhash correlate with the containment (\consPosLow{} and
\consPosHigh) and hardly with the resemblance (at most \resConsMrshSd).

\subsection{Q1: the ranking depends on the question}
\label{sec:q1}

Q1 is answered yes. We found \nSubstantial{} substantial inversions (\nSignificant{}
significant inversions in all). All but one are between a provenance truth and a byte or
content truth; the remaining one is between byte containment and content containment
(Table~\ref{tab:inversions}). Kendall's $\tau$ between a provenance ranking and a byte or
content ranking is between \tauCrossLow{} and \tauCrossHigh, against \tauSame{} between the two provenance truths
and between containment and resemblance. Holm's correction applied within each truth instead
of over the \nComparisons{} comparisons gives the same counts. Every substantial inversion is listed with
its intervals in the supplementary material.

\begin{table}[!htbp]
\centering
\caption{Substantial inversions and Kendall's $\tau$ between the rankings of each pair of
truths (eleven tools).}
\label{tab:inversions}
\small
\adjustbox{max width=\linewidth}{\begin{tabular}{llrr}
\toprule
Truth & Truth & Substantial inversions & Kendall $\tau$ \\
\midrule
Same lineage & Direct descent & 0 & $+1.000$ \\
Same lineage & Byte containment & 20 & $+0.170$ \\
Same lineage & Byte resemblance & 19 & $+0.170$ \\
Same lineage & Content containment & 19 & $+0.207$ \\
Direct descent & Byte containment & 20 & $+0.170$ \\
Direct descent & Byte resemblance & 19 & $+0.170$ \\
Direct descent & Content containment & 19 & $+0.207$ \\
Byte containment & Byte resemblance & 0 & $+1.000$ \\
Byte containment & Content containment & 1 & $+0.962$ \\
Byte resemblance & Content containment & 0 & $+0.962$ \\
\midrule
\multicolumn{2}{l}{Total} & 117 & \\
\bottomrule
\end{tabular}
 }
\end{table}

Because several tools are versions of one another, the count of \nSubstantial{} repeats the
same finding across versions. When the tools are grouped into six algorithm families (ssdeep
and its variants, TLSH, sdhash, mrsh-v2, LZJD, FbHash-E), the inversions concern
\nFamilyPairs{} pairs of families. This grouping is descriptive and was not preregistered.
Table~\ref{tab:differences} gives the differences for the current versions (ssdeep 2.14.1,
TLSH 5.0.0): in each pair, the first tool is ahead for provenance and behind for byte
containment, and LZJD is also ahead of sdhash for content containment.

\begin{table}[!htbp]
\centering
\caption{Differences of measure between tools of the five pairs of algorithm families that
show substantial inversions (point estimates, current versions).}
\label{tab:differences}
\small
\adjustbox{max width=\linewidth}{\begin{tabular}{lrrr}
\toprule
$X - Y$ & Same lineage & Byte containment & Content containment \\
 & (AUC) & (Spearman) & (Spearman) \\
\midrule
FbHash-E $-$ mrsh-v2 & $+0.038$ & $-0.060$ & $-0.044$ \\
LZJD $-$ ssdeep 2.14.1 & $+0.141$ & $-0.102$ & $-0.023$ \\
sdhash 4.0 $-$ ssdeep 2.14.1 & $+0.123$ & $-0.065$ & $-0.097$ \\
TLSH 5.0.0 $-$ ssdeep 2.14.1 & $+0.097$ & $-0.163$ & $-0.109$ \\
LZJD $-$ sdhash 4.0 & $+0.018$ & $-0.037$ & $+0.074$ \\
\bottomrule
\end{tabular}
 }
\end{table}

The version matters little: ssdeep 2.13 and 2.14.1 give the same measures to the third
decimal, and the three versions of TLSH differ by at most \tlshVersionsMax. The variant matters:
ssdeeper 4b gains \fourBGain{} in AUC for provenance over ssdeep 2.14.1 and loses \fourBLoss{}
in Spearman's correlation for byte containment.

\paragraph{Predictions}
Of the \nDeclared{} substantial inversions observed on the pilot, \nConfirmed{} were
reproduced on the new files, between the same truths and in the same directions. The
\nUnconfirmed{} that were not reproduced all concern the same pair of tools, FbHash-E and
sdhash, and the \nNew{} new
substantial inversions all involve sdhash: its byte ranking, second on the pilot, is sixth on
the main dataset. Apart from sdhash, the pilot and the main dataset agree on every
substantial inversion.

\subsection{Q2: behaviour per mutation}
\label{sec:q2}

Table~\ref{tab:families} gives the detection rate per family of mutation at a false-positive
rate of $10^{-3}$ under the same-lineage truth, and Table~\ref{tab:mutations} the detail per
mutation and level, for seven tools: the current version of each algorithm family and
ssdeeper 4b. The tables for the
eleven tools, with the AUC per mutation, are in the supplementary material. sdhash detects
nothing at this rate, for the reason given in Section~\ref{sec:q3}.

\begin{table*}[!htbp]
\centering
\caption{Detection rate per family of mutation at FPR $10^{-3}$ (same lineage; pairs of the
family pooled, threshold set on all unrelated pairs).}
\label{tab:families}
\small
\adjustbox{max width=\linewidth}{\begin{tabular}{lrccccccc}
\toprule
Family & Pairs & ssdeep 2.14.1 & ssdeeper 4b & TLSH 5.0.0 & sdhash 4.0 & mrsh-v2 & LZJD & FbHash-E \\
\midrule
Control & 4,680 & 1.00 & 1.00 & 1.00 & 0.00 & 1.00 & 1.00 & 1.00 \\
Synthetic & 173,037 & 0.57 & 0.69 & 0.41 & 0.00 & 0.91 & 0.56 & 0.76 \\
Realistic & 27,748 & 0.40 & 0.45 & 0.42 & 0.00 & 0.51 & 0.48 & 0.47 \\
Siblings & 14,040 & 0.28 & 0.38 & 0.18 & 0.00 & 0.69 & 0.29 & 0.47 \\
\bottomrule
\end{tabular}
 }
\end{table*}

\begin{table*}[!htbp]
\centering
\caption{Detection rate per mutation and level at FPR $10^{-3}$ (same lineage; threshold set
on all unrelated pairs). Levels: share of the file removed (truncation), kept (fragment),
changed (noise), inserted or deleted, or share of the lines or words edited; multiple of the
file size added (append, prepend) or of the host size (embedding); number of blocks
(permutation); JPEG quality, resize factor or share of each dimension cropped; for ZIP
wrapping, 1 = stored and 0 = compressed.}
\label{tab:mutations}
\scriptsize
\adjustbox{max width=\linewidth, max totalheight=0.8\textheight}{\begin{tabular}{llccccccc}
\toprule
Mutation & Level & ssdeep 2.14.1 & ssdeeper 4b & TLSH 5.0.0 & sdhash 4.0 & mrsh-v2 & LZJD & FbHash-E \\
\midrule
Copy & 1 & 1.00 & 1.00 & 1.00 & 0.00 & 1.00 & 1.00 & 1.00 \\
\midrule
Siblings &  & 0.28 & 0.38 & 0.18 & 0.00 & 0.69 & 0.29 & 0.47 \\
\midrule
Prepend & 0.1 & 0.99 & 1.00 & 0.96 & 0.00 & 1.00 & 0.99 & 1.00 \\
Prepend & 1.0 & 0.75 & 0.96 & 0.00 & 0.00 & 1.00 & 0.00 & 0.87 \\
Prepend & 4.0 & 0.00 & 0.30 & 0.00 & 0.00 & 1.00 & 0.00 & 0.00 \\
Append & 0.1 & 0.99 & 1.00 & 0.96 & 0.00 & 1.00 & 1.00 & 1.00 \\
Append & 1.0 & 0.76 & 0.96 & 0.00 & 0.00 & 1.00 & 0.55 & 0.87 \\
Append & 4.0 & 0.00 & 0.33 & 0.00 & 0.00 & 1.00 & 0.00 & 0.00 \\
Random noise & 0.0001 & 0.74 & 0.93 & 1.00 & 0.00 & 1.00 & 1.00 & 1.00 \\
Random noise & 0.001 & 0.36 & 0.65 & 1.00 & 0.00 & 1.00 & 1.00 & 1.00 \\
Random noise & 0.01 & 0.03 & 0.24 & 1.00 & 0.00 & 0.02 & 1.00 & 1.00 \\
Random noise & 0.05 & 0.00 & 0.01 & 0.83 & 0.00 & 0.00 & 0.97 & 0.99 \\
Fragment & 0.01 & 0.00 & 0.00 & 0.00 & 0.00 & 0.43 & 0.00 & 0.01 \\
Fragment & 0.05 & 0.00 & 0.00 & 0.00 & 0.00 & 0.72 & 0.00 & 0.04 \\
Fragment & 0.1 & 0.00 & 0.02 & 0.00 & 0.00 & 0.84 & 0.00 & 0.13 \\
Fragment & 0.25 & 0.14 & 0.62 & 0.00 & 0.00 & 0.96 & 0.00 & 0.82 \\
Fragment & 0.5 & 0.89 & 0.97 & 0.00 & 0.00 & 0.99 & 0.38 & 0.99 \\
Embedding & 1.0 & 0.80 & 0.94 & 0.00 & 0.00 & 1.00 & 0.25 & 0.92 \\
Embedding & 4.0 & 0.08 & 0.34 & 0.00 & 0.00 & 1.00 & 0.01 & 0.23 \\
Embedding & 16.0 & 0.01 & 0.02 & 0.00 & 0.00 & 1.00 & 0.00 & 0.02 \\
Insertion & 0.01 & 1.00 & 1.00 & 1.00 & 0.00 & 1.00 & 1.00 & 1.00 \\
Insertion & 0.1 & 0.99 & 1.00 & 0.96 & 0.00 & 1.00 & 1.00 & 1.00 \\
Insertion & 0.5 & 0.88 & 0.98 & 0.10 & 0.00 & 1.00 & 0.67 & 0.96 \\
Block permutation & 2 & 0.99 & 1.00 & 1.00 & 0.00 & 1.00 & 1.00 & 1.00 \\
Block permutation & 8 & 0.98 & 0.99 & 1.00 & 0.00 & 1.00 & 1.00 & 1.00 \\
Block permutation & 32 & 0.51 & 0.71 & 1.00 & 0.00 & 0.98 & 1.00 & 1.00 \\
Deletion & 0.01 & 1.00 & 1.00 & 1.00 & 0.00 & 1.00 & 1.00 & 1.00 \\
Deletion & 0.1 & 0.99 & 1.00 & 0.99 & 0.00 & 1.00 & 1.00 & 1.00 \\
Deletion & 0.5 & 0.82 & 0.99 & 0.00 & 0.00 & 1.00 & 0.66 & 1.00 \\
Truncation (start) & 0.1 & 1.00 & 1.00 & 0.95 & 0.00 & 1.00 & 1.00 & 1.00 \\
Truncation (start) & 0.3 & 0.97 & 0.99 & 0.25 & 0.00 & 1.00 & 0.87 & 1.00 \\
Truncation (start) & 0.5 & 0.82 & 0.96 & 0.00 & 0.00 & 0.99 & 0.24 & 0.99 \\
Truncation (start) & 0.7 & 0.21 & 0.79 & 0.00 & 0.00 & 0.95 & 0.01 & 0.89 \\
Truncation (start) & 0.9 & 0.00 & 0.01 & 0.00 & 0.00 & 0.80 & 0.00 & 0.12 \\
Truncation (end) & 0.1 & 1.00 & 1.00 & 0.95 & 0.00 & 1.00 & 1.00 & 1.00 \\
Truncation (end) & 0.3 & 1.00 & 1.00 & 0.24 & 0.00 & 1.00 & 1.00 & 1.00 \\
Truncation (end) & 0.5 & 0.93 & 0.99 & 0.00 & 0.00 & 1.00 & 1.00 & 1.00 \\
Truncation (end) & 0.7 & 0.39 & 0.89 & 0.00 & 0.00 & 0.98 & 0.16 & 0.98 \\
Truncation (end) & 0.9 & 0.02 & 0.04 & 0.00 & 0.00 & 0.86 & 0.00 & 0.13 \\
\midrule
Office edit & 0.01 & 0.52 & 0.57 & 0.46 & 0.00 & 0.57 & 0.56 & 0.47 \\
Office edit & 0.05 & 0.51 & 0.56 & 0.45 & 0.00 & 0.55 & 0.55 & 0.45 \\
Office edit & 0.2 & 0.51 & 0.55 & 0.44 & 0.00 & 0.56 & 0.53 & 0.45 \\
Text edit & 0.01 & 0.88 & 0.97 & 1.00 & 0.00 & 1.00 & 1.00 & 1.00 \\
Text edit & 0.05 & 0.69 & 0.89 & 0.98 & 0.00 & 0.99 & 1.00 & 1.00 \\
Text edit & 0.2 & 0.35 & 0.72 & 0.87 & 0.00 & 0.81 & 0.99 & 1.00 \\
gzip wrapping & 1 & 0.09 & 0.14 & 0.09 & 0.00 & 0.25 & 0.16 & 0.16 \\
ZIP wrapping & 0 & 0.09 & 0.14 & 0.09 & 0.00 & 0.25 & 0.16 & 0.16 \\
ZIP wrapping & 1 & 1.00 & 1.00 & 1.00 & 0.00 & 1.00 & 1.00 & 1.00 \\
Image crop & 0.1 & 0.00 & 0.00 & 0.02 & 0.00 & 0.00 & 0.00 & 0.00 \\
Image crop & 0.3 & 0.00 & 0.00 & 0.00 & 0.00 & 0.00 & 0.00 & 0.00 \\
Image recompression & 50 & 0.00 & 0.00 & 0.00 & 0.00 & 0.00 & 0.00 & 0.00 \\
Image recompression & 75 & 0.00 & 0.00 & 0.00 & 0.00 & 0.00 & 0.00 & 0.00 \\
Image recompression & 90 & 0.00 & 0.00 & 0.03 & 0.00 & 0.00 & 0.00 & 0.00 \\
Image resize & 0.5 & 0.00 & 0.00 & 0.00 & 0.00 & 0.00 & 0.00 & 0.00 \\
Image resize & 0.9 & 0.00 & 0.00 & 0.02 & 0.00 & 0.00 & 0.00 & 0.00 \\
JPEG comment & 64 & 1.00 & 1.00 & 1.00 & 0.00 & 1.00 & 1.00 & 1.00 \\
JPEG comment & 4096 & 1.00 & 1.00 & 0.93 & 0.00 & 1.00 & 1.00 & 1.00 \\
JPEG EXIF date & 1 & 1.00 & 1.00 & 1.00 & 0.00 & 1.00 & 1.00 & 1.00 \\
Office metadata & 1 & 0.52 & 0.57 & 0.51 & 0.00 & 0.58 & 0.56 & 0.49 \\
PDF incremental update & 1 & 1.00 & 1.00 & 1.00 & 0.00 & 1.00 & 1.00 & 1.00 \\
ZIP recompression & 1 & 0.49 & 0.53 & 0.46 & 0.00 & 0.67 & 0.50 & 0.39 \\
ZIP recompression & 9 & 0.59 & 0.62 & 0.50 & 0.00 & 0.67 & 0.61 & 0.46 \\
LibreOffice re-save & 1 & 0.10 & 0.12 & 0.03 & 0.00 & 0.23 & 0.19 & 0.33 \\
\bottomrule
\end{tabular}
 }
\end{table*}

Apart from sdhash, the tools differ much more on synthetic manipulations (\famSynthLow{} to
\famSynthHigh{} over the family) than on realistic ones (\famRealLow{} to \famRealHigh). Three behaviours can be read from the detail.
\begin{itemize}
\item \emph{Containment.} Only mrsh-v2 recognises small fragments (\mrshFragOne{} for fragments of 1\%
of the file, \mrshFragTen{} for 10\%), files embedded in a host four or sixteen times larger (\mrshEmbed),
and files to which four times their size has been appended (\mrshEmbed). FbHash-E, ssdeep and
ssdeeper 4b lose them gradually; TLSH and LZJD lose them first.
\item \emph{Noise.} With 1\% of the bytes changed at random, FbHash-E, LZJD and TLSH still
detect nearly all versions (\noiseResistLow{} to \noiseResistHigh), while mrsh-v2 (\noiseMrsh) and ssdeep (\noiseSsdeep) no
longer do. At 5\%, FbHash-E and LZJD still detect \noiseFiveLow{} to \noiseFiveHigh.
\item \emph{Realistic edits.} Office edits, changes of metadata alone and package
recompression are detected in about half of the cases by every tool but sdhash (\officeEditLow{} to
\officeEditHigh): rewriting a compressed package changes most of its bytes. Re-saving in LibreOffice is
the hardest realistic mutation on documents (\libreSaveLow{} to \libreSaveHigh). No tool detects images that were
recompressed, resized or cropped (at most \imagesMax), as expected from methods that compare bytes.
\end{itemize}

\subsection{Q3: low false-positive rates}
\label{sec:q3}

At a false-positive rate of $10^{-3}$, mrsh-v2 detects \tprMrsh{} of the related pairs, FbHash-E
\tprFbhash, ssdeeper 4b \tprFourB, LZJD and ssdeep about \tprLzjdSsdeep{} and TLSH \tprTlsh{} (Table~\ref{tab:main}).
The scores needed to reach this rate on all unrelated pairs differ widely between tools: above
\thrFbhash{} for FbHash-E, \thrSsdeep{} for ssdeep 2.14.1, \thrLzjd{} for LZJD and \thrMrsh{} for mrsh-v2, and a distance below \thrTlsh{}
for TLSH 5.0.0. For ssdeeper nomax, accepting any score above zero already keeps the
false-positive rate below $10^{-3}$, which agrees
with the lower false-positive rate that its authors expected from this modification. The rate at $10^{-4}$ is not
reported: the two folds hold \foldOne{} and \foldTwo{} unrelated pairs, and the rule would require
one million in each. The rates at $10^{-3}$ are stable: over \tprPartitions{} random partitions
of the originals into two folds, the rate of each tool varies by at most \tprEtendueMax, and
with the partition of the article fixed, its 95\% interval over originals has a half-width of
at most \tprDemiLargeurMax{} (supplementary material).

A threshold-free measure can hide what happens at such a rate. For fragments of 1\% of the file, FbHash-E has the
highest AUC of all tools (\fragAucFbhash), because it scores most fragments above most unrelated
pairs; but most of these scores are below \thrFbhash, and it detects \fragTprFbhash\% of the fragments at an FPR of
$10^{-3}$.

sdhash 4.0 detects nothing at $10^{-3}$. It gives its maximum score, 100, to \sdMax{} unrelated
pairs (\sdMaxShare\%), whose median chunk-based byte containment is zero. These pairs are
concentrated on a few files: \sdOriginals{} originals, between \sdSizeMin{} and
\sdSizeMax{}~MB (apk, PostScript and office files), score 100 against more than half of their
unrelated partners, one of them against \sdWorst{}, and they account for
\sdOriginalsShare\% of these pairs. We checked five of the pairs with the sdhash command
itself, outside the benchmark: it also returns 100. Any threshold that detects a related pair
therefore has a false-positive rate of at least \sdMaxShare\% on this dataset, although the
AUC of sdhash 4.0 is \provAucSdhash. The pilot showed the same behaviour on \pilotSdhashShare\% of its unrelated pairs.

We traced these scores to the way sdhash 4.0 fills its Bloom filters. A digest is a sequence of
filters of 2,048 bits, and a filter is closed once it holds 160 features. In the source code
(function \texttt{gen\_chunk\_hash}), the bits of a feature are set in the current filter
before the tool checks whether the feature was already seen in the file, and a feature
already seen is not counted towards the 160. When a file repeats part of its own content,
the current filter receives the bits of every repeated feature without being closed, and
fills up. A full filter contains any other filter: every filter of a digest with fewer
filters finds a complete match in it, and the score is 100. We reproduced this with a
synthetic file: a random block of 100~kB repeated twenty times gives a digest in which one
filter has all its 2,048 bits set, and this file scores 100 against 80~kB of unrelated random
bytes, while files without repeated content score \satRandomFour{} against the same bytes (script in the
data deposit, \citealp{depot}).

We then counted the bits set in every filter of the digests of the originals
(Table~\ref{tab:filters}). A filter that holds 160 features has at most 800 bits set. Of the
\sfRead{} originals digested in stream mode, \sfOver{} (\sfOverShare\%) have a filter beyond
this bound, and \sfFull{} have a filter with at most \sfFullUnset{} of its 2,048 bits unset,
among them the \sdOriginals{} originals described above. The score of an unrelated pair
follows the fill of this filter. sdhash looks up the filters of the digest that has fewer
filters in the other digest; when the fullest filter of that other digest is within the
bound, the median score of the unrelated pairs is \sfMedianWithin, and it rises to \sfMedians{} in the
successive bands of Table~\ref{tab:filters}. When the filter is almost full,
\sfFullPairsMaxShare\% of the \sfFullPairs{} pairs score 100. All \sdMax{} unrelated pairs
that score 100 contain one of the \sfFull{} originals, \sfFullPairsMax{} of them as the
digest with more filters. The overfilled filters therefore raise the scores of
\sfOverPairsShare\% of the unrelated pairs, and not only of those that reach 100. The
\sfBlock{} originals above 16~MB are digested in block mode, which we did not examine; none
of their \sfBlockPairs{} unrelated pairs scores 100. We neither modified the tool nor tested a corrected version: every
result above is that of sdhash 4.0 as distributed.

\begin{table}[!htbp]
\centering
\caption{sdhash 4.0: scores of the unrelated pairs (median, 99th percentile, number of
pairs at 100) according to the number of bits set in the fullest filter of the digest that
has more filters. Originals are counted by their own fullest filter.}
\label{tab:filters}
\small\setlength{\tabcolsep}{2pt}
\begin{tabular}{lrrrrr}
\toprule
 & & \multicolumn{4}{c}{Unrelated pairs} \\
\cmidrule(lr){3-6}
Bits set & Originals & Pairs & Median & 99th pct. & At 100 \\
\midrule
at most 800 & 3,931 & 669,274 & 1 & 15 & 4 \\
801 to 1,200 & 498 & 146,059 & 16 & 40 & 0 \\
1,201 to 1,600 & 128 & 39,247 & 49 & 67 & 0 \\
1,601 to 2,000 & 68 & 21,582 & 80 & 96 & 0 \\
2,001 to 2,040 & 5 & 1,715 & 98 & 99 & 0 \\
2,041 to 2,048 & 37 & 10,864 & 100 & 100 & 10,674 \\
\bottomrule
\end{tabular}
 \end{table}

\paragraph{sdhash 3.4}
\label{sec:sdhash34}
The project page of sdhash, to which sdhash.org redirects and which has not changed since
2014, gives version 3.4 as the stable one and calls version 4.0 ``very, very experimental''.
The repository has not changed since 4.0, released in December 2013 and not marked as a
pre-release; the tool is no longer maintained, so we did not report the defect. The check that
lets a filter fill beyond 160 features was added in 4.0. With 3.4, the synthetic file above
has no filter with more than \sdThreeBits{} bits set, and scores \satScoreThree{} against the unrelated random
bytes. We therefore measured sdhash 3.4 on the main dataset after all the results above were
computed, with the same benchmark, the same comparator and the same analysis code (a
deviation, Section~\ref{sec:deviations}). Its comparator returns the scores of its own command
on the \devPairs{} pairs of the development set, and it scores the same \sdThreeCoverage\% of the
pairs as 4.0. Table~\ref{tab:sdhash34} compares the two versions. sdhash 3.4 gives the maximum
score to \sdThreeMax{} unrelated pair. For provenance, its AUC is \sdThreeAuc{}, higher than that
of 4.0 by \sdThreeAucDiff{} (95\% interval [\sdThreeAucDiffLo, \sdThreeAucDiffHi]), second only
to FbHash-E, and it detects \sdThreeTpr{} of the related pairs at an FPR of $10^{-3}$, more than
mrsh-v2 (\sdThreeMrshTpr). For byte containment, its correlation (\sdThreeRho) is higher than
that of mrsh-v2 (\sdThreeMrshRho), and at $10^{-3}$ it detects \sdThreeFrag{} of the fragments of
1\%, against \sdThreeMrshFrag{} for mrsh-v2. The rankings, the inversions and Q1 above are those
of the preregistered set; they are not recomputed with sdhash 3.4. At a false-positive rate of
$10^{-3}$, the two versions of sdhash are the last and the first of the twelve configurations
for provenance.
\ifdefined\sdTimeCpu
The two versions were then timed side by side on another machine (\sdTimeCpu), with the sample
and the rule of the timing campaign (Section~\ref{sec:cost}); the three runs of each step differ
by at most \sdTimeSpread\%. sdhash 3.4 computes the digests in the time of 4.0 to within
\sdTimeDigDiff\% (\sdTimeDigThree{}~s against \sdTimeDigFour{}~s, one core each), with a peak memory
of \sdTimeMemThree{}~MiB against \sdTimeMemFour{}~MiB, and compares the pairs \sdTimeCmpSpeed{} times
faster (\sdTimeCmpThree{}~s against \sdTimeCmpFour{}~s). On that machine, 4.0 gives every pair the
score it had in the timing campaign. Table~\ref{tab:cost} keeps the times of that campaign.
\fi

\begin{table}[!htbp]
\centering
\caption{sdhash 4.0, preregistered, and sdhash 3.4, measured afterwards, on the main dataset,
with the analysis code of the article: point estimate, 95\% interval over resamples of
originals, and in parentheses the rank among the eleven preregistered configurations (4.0) or
among these and 3.4 (3.4); detection rates at a false-positive rate of $10^{-3}$, calibrated on
two folds for same lineage and with one threshold on all unrelated pairs for fragments.}
\label{tab:sdhash34}
\small
\adjustbox{max width=\linewidth}{\begin{tabular}{lll}
\toprule
Measure & sdhash 4.0 & sdhash 3.4 \\
\midrule
Same lineage, AUC & 0.895 [0.891, 0.899] (4) & 0.938 [0.937, 0.939] (2) \\
Direct descent, AUC & 0.902 [0.897, 0.905] (4) & 0.943 [0.942, 0.944] (2) \\
Byte containment, Spearman & 0.571 [0.561, 0.582] (6) & 0.823 [0.816, 0.832] (1) \\
Content containment, Spearman & 0.446 [0.433, 0.459] (7) & 0.684 [0.675, 0.693] (1) \\
Same lineage, TPR at FPR $10^{-3}$ & 0.000 & 0.876 \\
Fragments of 1\%, TPR at FPR $10^{-3}$ & 0.000 & 0.484 \\
Unrelated pairs scored 100 & 10,678 & 1 \\
\bottomrule
\end{tabular}
 }
\end{table}

\subsection{Sensitivity analyses}
\label{sec:sensitivity}

None of the five preregistered sensitivity analyses changes the answer to Q1
(Table~\ref{tab:sensitivity}). The minimal difference of 0.01 is the same number for an AUC
and for a correlation; with 0.05 or 0.10 for Spearman's correlation, \nSubstRhoFive{} and
\nSubstRhoTen{} substantial inversions remain (descriptive, not preregistered). With chunks of 128 or 512 bytes instead of 256, mrsh-v2
remains first for byte containment. Removing the \sensBPairs{} unrelated pairs whose byte containment
is at least 0.25 changes no AUC by more than \sensBMaxChange. Ranking (ii) and the population common
to the five truths both give \nSubstantial{} substantial inversions.

\begin{table}[!htbp]
\centering
\caption{Sensitivity analyses (a), (b), (c) and (e); analysis (d) is in
Table~\ref{tab:exact}.}
\label{tab:sensitivity}
\small
\adjustbox{max width=\linewidth}{\begin{tabular}{p{0.42\linewidth}p{0.5\linewidth}}
\toprule
Analysis & Result \\
\midrule
(a) Byte containment, 128-byte chunks & top: mrsh-v2 ($\rho$ = 0.780) \\
(a) Byte containment, 512-byte chunks & top: mrsh-v2 ($\rho$ = 0.888) \\
(b) Same lineage, without unrelated pairs of byte containment $\geq 0.25$ (315 pairs) & largest AUC change 0.000; order unchanged \\
(b) Direct descent, without unrelated pairs of byte containment $\geq 0.25$ (315 pairs) & largest AUC change 0.000; order unchanged \\
(c) Pairs scored by all tools & 117 substantial inversions \\
(e) Pairs judged by all five truths & 117 substantial inversions \\
\bottomrule
\end{tabular}
 }
\end{table}

The exact measure (analysis (d), Table~\ref{tab:exact}) shows that the chunk-based truth
stays within a few hundredths of it for most mutations, and underestimates it for random
noise (median $-0.45$) and text edits ($-0.32$): each scattered change destroys a whole
chunk. For these mutations the byte truths are lower bounds, as stated in
Section~\ref{sec:truths}. The provenance truths do not depend on them.

\begin{table}[!htbp]
\centering
\caption{Chunk-based minus exact byte containment on the sample, per mutation (mutations with
at least 20 pairs).}
\label{tab:exact}
\small
\adjustbox{max width=\linewidth}{\begin{tabular}{lrrr}
\toprule
Mutation & Pairs & Median & Range \\
\midrule
Prepend & 60 & $-0.005$ & $[-0.163, 0.000]$ \\
Append & 60 & $-0.002$ & $[-0.061, 0.000]$ \\
Random noise & 80 & $-0.452$ & $[-0.954, -0.013]$ \\
Copy & 20 & $0.000$ & $[0.000, 0.000]$ \\
Office edit & 60 & $-0.021$ & $[-0.258, +0.007]$ \\
Text edit & 60 & $-0.318$ & $[-0.906, 0.000]$ \\
gzip wrapping & 20 & $-0.006$ & $[-0.034, 0.000]$ \\
ZIP wrapping & 40 & $-0.002$ & $[-0.138, 0.000]$ \\
Fragment & 97 & $-0.058$ & $[-1.000, 0.000]$ \\
Image crop & 40 & $0.000$ & $[-0.092, 0.000]$ \\
Image recompression & 60 & $-0.001$ & $[-0.111, 0.000]$ \\
Image resize & 40 & $-0.001$ & $[-0.027, +0.027]$ \\
Embedding & 60 & $-0.005$ & $[-0.159, 0.000]$ \\
Insertion & 60 & $-0.011$ & $[-0.523, 0.000]$ \\
JPEG comment & 40 & $-0.003$ & $[-0.067, 0.000]$ \\
JPEG EXIF date & 20 & $-0.001$ & $[-0.103, 0.000]$ \\
Office metadata & 20 & $-0.028$ & $[-0.168, +0.051]$ \\
PDF incremental update & 20 & $-0.003$ & $[-0.036, 0.000]$ \\
Block permutation & 60 & $-0.042$ & $[-0.851, -0.001]$ \\
ZIP recompression & 40 & $-0.038$ & $[-0.318, +0.025]$ \\
LibreOffice re-save & 20 & $-0.067$ & $[-0.633, -0.001]$ \\
Unrelated & 200 & $-0.005$ & $[-0.374, +0.583]$ \\
Deletion & 60 & $-0.044$ & $[-0.583, 0.000]$ \\
Truncation (start) & 100 & $-0.008$ & $[-0.269, 0.000]$ \\
Truncation (end) & 100 & $-0.002$ & $[-0.196, 0.000]$ \\
\bottomrule
\end{tabular}
 }
\end{table}

\subsection{Q4: cost}
\label{sec:cost}

Costs were measured in a separate campaign. The machine, a virtual machine reserved for the
campaign and otherwise idle, had \timeRamGiB~GiB of memory and \timeCores{} cores (\timeCpu). The sample was
drawn as preregistered: \timeShare\% of the originals of each extension (\timeOriginals{} originals), all their
versions (\timeFiles{} files, \timeGB~GB) and the \timePairs{} pairs that they form among themselves. The files
were copied to memory so that times do not include the network file system. Each tool ran
four times, the first run being discarded, in an order that rotates at each run;
Table~\ref{tab:cost} gives the medians of the three measured runs. Every tool uses one core,
except the batch program of FbHash-E, which uses \cThreads{} threads. The total time is the time
to compute the digests of the \timeFiles{} files and to compare the \timePairs{} pairs. No ranking
inference is made on times.

\begin{table*}[!htbp]
\centering
\caption{Cost on the timing sample (medians of three runs): digest throughput and peak
memory, comparison rate and peak memory, total time, and digest size. $\dagger$: the batch
program that we built around the authors' classes of FbHash-E computes each digest when a
pair first needs it and keeps it in memory until its last pair: its comparison columns
include the digests, and no digest file is written. It runs \cThreads{} threads; the other tools
use one core.}
\label{tab:cost}
\small
\adjustbox{max width=\linewidth}{\begin{tabular}{lrrrrrrr}
\toprule
 & \multicolumn{2}{c}{Digests} & \multicolumn{2}{c}{Comparison} & & \multicolumn{2}{c}{Digest size (bytes)} \\
\cmidrule(lr){2-3}\cmidrule(lr){4-5}\cmidrule(lr){7-8}
Tool & MiB/s & Peak memory (MiB) & Pairs/s & Peak memory (MiB) & Total time (s) & Median & Maximum \\
\midrule
ssdeep 2.14.1 & 126.7 & 2 & 130,430 & 17 & 90 & 78 & 105 \\
ssdeep 2.13 & 152.2 & 2 & 114,912 & 17 & 75 & 78 & 105 \\
ssdeeper nomax & 181.0 & 2 & 123,459 & 17 & 63 & 81 & 136 \\
ssdeeper 4b & 191.3 & 2 & 121,253 & 17 & 60 & 97 & 263 \\
TLSH 5.0.0 & 150.6 & 287 & 131,632 & 18 & 76 & 72 & 72 \\
TLSH 3.4.0 & 32.7 & 253 & 134,663 & 17 & 350 & 70 & 70 \\
TLSH 3.4.4 & 32.6 & 253 & 133,502 & 17 & 351 & 70 & 70 \\
sdhash 4.0 & 44.7 & 499 & 858 & 444 & 271 & 2,495 & 2,731,912 \\
mrsh-v2 & 157.3 & 255 & 778 & 116 & 90 & 1,038 & 4,218,389 \\
LZJD & 5.0 & 3,589 & 23,885 & 43 & 2,272 & 5,464 & 5,464 \\
FbHash-E$^{\dagger}$ & -- & -- & 2.9 & 31,741 & 4,473 & -- & -- \\
\bottomrule
\end{tabular}
 }
\end{table*}

\paragraph{Digests} The four ssdeep configurations, TLSH~5.0.0 and mrsh-v2 process \cDebFastMin{}
to \cDebFastMax{}~MiB/s. sdhash processes \cDebSdhash~MiB/s and the two TLSH~3.4 versions
\cDebTlshA~MiB/s, against \cDebTlsh{} for version 5.0.0. LZJD is the slowest of the tools that
write digests (\cDebLzjd~MiB/s). Memory follows the way files are read. ssdeep reads by blocks
and needs \cMemSsdeep~MiB. The peaks of TLSH and mrsh-v2 (\cMemTlshA{} to \cMemTlsh~MiB) are the
size of the largest file of the sample (\cLargestMiB~MiB), which they load whole; sdhash needs
about twice that (\cMemSdhash~MiB) and LZJD \cMemLzjd~MiB.

\paragraph{Comparison} Comparing the \timePairs{} pairs takes \cCmpSSsdeep~s for ssdeep and TLSH and
\cCmpSLzjd~s for LZJD. At this size the time is mostly that of starting the program, and their
rates in Table~\ref{tab:cost} are lower bounds. sdhash and mrsh-v2 take \cCmpSSdhash{} and
\cCmpSMrsh~s (\cPairsSdhash{} and \cPairsMrsh{} pairs per second). Their digests grow with the
file: the median digest is \cDigMedSdhash{} for sdhash and \cDigMedMrsh{} for mrsh-v2, and the
largest \cDigMaxSdhash{} and \cDigMaxMrsh. An ssdeep digest never exceeds \cDigMaxFourB, a TLSH
digest has \cDigMaxTlshA{} or \cDigMaxTlsh, and an LZJD digest always has \cDigMaxLzjd.

\paragraph{Total} The ssdeep configurations, TLSH~5.0.0 and mrsh-v2 process the sample in
\cTotFastMin{} to \cTotFastMax~s, sdhash in \cTotSdhash~s, the TLSH~3.4 versions in
\cTotTlshA~s and LZJD in \cTotLzjd~s. FbHash-E takes \cTotFbhash~s with \cThreads{} threads,
\cFbRatioMin{} to \cFbRatioMax{} times the time of an ssdeep configuration on one core, and its
process reaches \cFbMemGiB~GiB, within a Java heap that we bound at 60\% of the free memory.
For every step that lasts more than one second, the three measured runs differ by at most
\coutSpread\%.

Cost does not order the tools as accuracy does. mrsh-v2, which keeps the highest detection
rate at low false-positive rates, costs as little as ssdeep to compute; its comparison is the
slowest of the tools that write digests, and its digests are the largest. FbHash-E, first for
provenance, is the most expensive on every column that we could measure.
 
\subsection{Q5: replay}
\label{sec:replay}

The campaign can be replayed at three levels, which do not have the same answer.

\emph{Analysis.} We ran the deposited analysis code a second time on the raw scores. The
bootstrap is seeded, and the two runs give identical output files for the inference and for
the inversion criterion. The SHA-256 digests of the result files were recorded before any
analysis.

\emph{Measurement.} The raw score of every pair is kept for every tool, so that every table
of this article can be recomputed without running a tool. Replaying the measurement itself
requires the dataset and the tool builds, which are defined by pinned sources and digests.
\ifdefined\coutDeterminism In the timing campaign, \coutDeterminism.\fi
\ifdefined\coutUnstableListed{} The benchmark lists \coutUnstableListed{} of these answers. Each involves a file of at least
\coutUnstableMinMB~MB, and \coutUnstableLargest{} involve the largest original of the sample
(\coutLargestOriginalMB~MB). The scores of FbHash-E are not at stake: the batch program that
we built around its classes records an empty score when the computation of a digest raises
an error, and it does not log the error. The main campaign has the same trace:
\fbNoScoreBig{} of the \fbNoScore{} pairs for which FbHash-E has no score involve a file of
\fbNoScoreBigMB~MB, while the other \fbNoScoreSmall{} involve a file of at most
\fbNoScoreSmallKB~kB.
\ifdefined\fbRerunScore
We ran these \fbNoScoreBig{} pairs again, alone and with one worker thread: both receive a
score (\fbRerunScore). Their empty score therefore came from our batch run and not from
FbHash-E.
\ifdefined\fbSecondSame
We then corrected the batch program, so that it logs every failure and computes the pairs
concerned again on one thread, and ran FbHash-E a second time on the whole dataset
(\fbSecondDuration). Of the \fbSecondPairs{} pairs, \fbSecondSame{} receive the same score as
in the campaign, \fbNoScoreSmall{} have no score in either run, and the \fbNoScoreBig{} pairs
above receive the score \fbRerunScore. No pair receives two different scores. The log of
this second run holds one failure, an exhausted Java heap during the digest of one of the
two versions of \fbNoScoreBigMB~MB; the pair received its score on the second attempt. The
campaign did not record its errors, and we attribute its \fbNoScoreBig{} empty scores to the
same failure. The \fbNoScoreSmall{} other pairs are not failures: their second file is a
short extract whose digest has fewer than two elements, and the comparison program of the
authors writes no score in that case. As preregistered, no score was changed: every table
uses the scores of the campaign, in which the \fbNoScoreBig{} pairs keep the lowest score.
\else
The most likely cause is memory exhaustion on the largest files, when many threads
share a bounded heap; the error itself was not recorded. As preregistered, no score was
changed after this check: these pairs keep the lowest score in every table.
\fi
\else
We attribute these empty scores to memory exhaustion on the largest files, when many threads
share a bounded heap. This attribution is not verified.
\fi
\fi

\emph{Dataset.} The dataset is defined by its bytes: the data deposit gives the SHA-256 digest
of each of its files. The mutations that call LibreOffice are not deterministic, and the
output of the image and compression libraries may depend on their versions: the
\nRealisticDeposited{} realistic versions are therefore deposited as they were measured, with
the originals. The \nProgramOriginals{} program files of NapierOne (executables, libraries,
Android packages) are not redistributed: NapierOne distributes them under terms that do not
extend to third parties. The \nRegenerated{} synthetic versions and control copies
(\pctRegenerated\% of the volume) depend only on the originals and on a pseudo-random generator
seeded for each version, and the \nProgramWrappers{} realistic versions of the program files
(ZIP and gzip wrappers, recompressed packages) only on these files. None is deposited: a
released script takes the program files from NapierOne, rebuilds the rest and checks each file
against its digest. \ifdefined\regenChecked Run on the generated dataset before the deposit, it
rebuilt all \regenChecked{} synthetic versions and copies\ifdefined\wrappersChecked{} and all
\wrappersChecked{} versions written by ZIP or gzip\fi{} with the measured digests.\fi
 
\section{Discussion}

\paragraph{Which tool for which question}
For an examiner, the practical reading is a choice by question, for corpora and mutations
like ours and among the eleven preregistered configurations. To find versions of a known
file, FbHash-E and mrsh-v2 rank highest, and mrsh-v2 keeps the highest detection rate at a
low false-positive rate. To attribute a fragment, or a file embedded in a larger one, mrsh-v2
is the only tool that keeps working on small fragments and large hosts. When changes are
scattered over the file, FbHash-E, LZJD and TLSH resist where mrsh-v2 and ssdeep fail.
ssdeep ranks last for provenance and in the middle for bytes. No tool recognises a
re-encoded image, and every tool misses about half of the office documents that were edited
and saved again. sdhash 3.4, measured outside the preregistered set, detects more related
pairs and more fragments of 1\% than mrsh-v2 at that rate (Table~\ref{tab:sdhash34}).

\paragraph{What a ranking means}
A ranking of approximate matching tools answers one question. Between provenance and bytes,
Kendall's $\tau$ falls to \tauCrossLow: two evaluations that use different ground truths can
disagree without either being wrong. An evaluation should say which question its ground
truth models, and a reader should take its ranking for that question only.

\paragraph{Scores and thresholds}
A high AUC does not guarantee a usable threshold. sdhash 4.0 ranks fourth for provenance, yet it
gives its maximum score to more than one unrelated pair in a hundred. The decision rule also
changes what a tool is said to detect. \citet{singh2022} report that FbHash-E ``can
correlate files with up to 10\% random-noise with 100\% detection rate'' and is ``able to
detect commonality as small as 1\% between the two documents with an appropriate similarity
score''. Our results agree with the first statement: with 5\% of the bytes changed, FbHash-E
still detects \noiseFiveFbhash{} of the versions at a false-positive rate of $10^{-3}$. They qualify the
second: FbHash-E ranks fragments of 1\% above unrelated pairs better than any other tool, but
detects fewer than one in a hundred of them at that rate. Detection rates should therefore be
reported at a stated false-positive rate, alongside threshold-free measures.

\paragraph{Synthetic and realistic mutations}
The synthetic manipulations separate the tools clearly, and the realistic ones much less
(Table~\ref{tab:families}). A test suite made of byte-level manipulations alone shows the
differences between the algorithms, but it overestimates what any of them recovers from
documents that were edited with an office suite, where about half of the versions are missed
by every tool.

\paragraph{Limits}
The provenance truths are the lineage that the generator constructs: they model the
examiner's question on generated versions, and do not measure real-world provenance between
the files of a corpus. The byte truths are lower bounds on the shared content. The results
hold for the corpora used and for the generator's mutations; with 180 originals per
extension, they do not weigh the formats as a seized disk would. Images are compared as
bytes and OLE documents are not interpreted. Each tool was run in its default configuration.
FbHash-E relies on document frequencies that its authors computed on about a thousand files
of the t5 corpus \citep{singh2022}, most of whose files we found in govdocs1 by their
digests; these files are excluded from our dataset, and FbHash-E also ranks first for provenance on the pairs whose
originals all come from NapierOne (AUC \napierFbhash, against \govdocsFbhash{} on those from govdocs1; this
check is descriptive).

\section{Deviations from the preregistration}
\label{sec:deviations}

All deviations are recorded, dated and justified in a file of the data deposit \citep{depot};
none changes the method.
\begin{itemize}
\item The main dataset has \nUnrelated{} unrelated pairs, not the 1.03 million estimated. The
generator applied the declared procedure; the estimate did not count the duplicate draws,
which are skipped. The deposit also called the detection rate at an FPR of $10^{-4}$
reportable ``at the limit''; under the preregistered rule it is not, and it is not reported.
\item The measurement stopped once, during sdhash, on a disk quota of the server's temporary
directory. It was resumed at sdhash with the temporary files in memory, and no completed
measurement was repeated.
\item Sensitivity analysis (a) required giving each tool's score to the truths computed with
128- and 512-byte chunks, a step that the deposit did not describe.
\item The sample of the timing campaign, drawn by the declared procedure, has \timeFiles{} files and
\timePairs{} pairs, not the ``about 9,000 files and 70,000 pairs'' estimated: the estimate counted
unrelated pairs whose other file is outside the sample. The files were copied to the memory
of the reserved machine, a virtual machine, so that times do not include the network file
system.
\item The grouping of the tools into algorithm families (Section~\ref{sec:q1}), the pooled
rates per family of mutation (Table~\ref{tab:families}), the description of the files
behind the maximum scores of sdhash, the search for their cause and the count of the bits of
its filters (Section~\ref{sec:q3}),
the comparison of the two source corpora, the uncertainty of the detection rates at
$10^{-3}$ (Section~\ref{sec:q3}) and the counts of inversions under a larger minimal difference
for Spearman's correlation (Section~\ref{sec:sensitivity}) were not preregistered. They are
descriptive.
\item sdhash 3.4 was added after all results were computed,
once we found that the project page of sdhash calls 4.0 experimental and 3.4 stable. It was
measured on the main dataset in a separate campaign, on a shared server, with the benchmark
and analysis code of the article (Section~\ref{sec:sdhash34}). Its times were measured
afterwards on another machine, side by side with 4.0, and are not in Table~\ref{tab:cost}. It
enters neither Q1 nor the rankings.
\item The data deposit does not hold the bytes of the synthetic versions and of the control
copies, as the preregistration announced, nor the program files of NapierOne and their
realistic versions: a deposited script takes the program files from NapierOne, rebuilds the other
files and checks each one against its digest (Section~\ref{sec:replay}).
\end{itemize}

\section{Conclusion}

On \nPairsMillion{} million pairs judged by five ground truths, the order of eleven approximate matching
tools changes with the examiner's question (\nSubstantial{} substantial inversions;
\nConfirmed{} of \nDeclared{} pilot inversions reproduced on new files). FbHash-E
leads for provenance and mrsh-v2 for shared bytes. At a false-positive rate of $10^{-3}$, only
mrsh-v2 of the eleven detects small fragments, while FbHash-E, LZJD and TLSH resist random
noise. Because the tools compare bytes, re-encoding hides a file: they miss at least three in
four files compressed into a gzip or ZIP archive, about half of the office documents edited and
saved again, and nearly all recompressed, resized or cropped images. A tool should be chosen for the question at hand, and an evaluation
should state the question it answers and report detection rates at a stated false-positive
rate.

\printcredits

\section*{Declaration of competing interest}

The author declares no known competing financial interests or personal relationships that
could have appeared to influence the work reported in this paper.

\section*{Funding}

This research did not receive any specific grant from funding agencies in the public,
commercial, or not-for-profit sectors.

\section*{Data availability}

The preregistration, the generator, the ground-truth specification, the benchmark, the tool
definitions and the analysis code are deposited on Zenodo \citep{prereg}. The raw scores of
every pair, the dataset manifest with the SHA-256 digest of every original, the list of
pairs with their truths, the measurement logs, every analysis output, the scripts written
after the preregistration, the record of deviations, the originals and the realistic versions
of the generated dataset (except the program files of NapierOne and their versions), the
SHA-256 digest of each of its files and the script that rebuilds the other files are deposited on Zenodo \citep{depot}.

\section*{Declaration of generative AI and AI-assisted technologies in the manuscript preparation process}

During the preparation of this work the author used generative AI tools based on large
language models to assist with the writing of software and analysis scripts and with the
drafting and revision of the text, to review the study protocol before its deposit, and to
review the manuscript before submission.
After using these tools, the author reviewed and edited the content as needed and takes full
responsibility for the content of the published article.

\bibliographystyle{cas-model2-names}

\clearpage
\onecolumn
\setcounter{section}{0}\setcounter{table}{0}\setcounter{figure}{0}
\renewcommand{\thesection}{S\arabic{section}}
\renewcommand{\thetable}{S\arabic{table}}
\renewcommand{\thefigure}{S\arabic{figure}}
\renewcommand{\theHsection}{S\arabic{section}}
\renewcommand{\theHtable}{S\arabic{table}}
\renewcommand{\theHfigure}{S\arabic{figure}}
\section*{Supplementary material}
\suppressfloats[t]

Every table below is generated from the result files by \texttt{article/tables.py}.
Tool names: ssd.\ 2.13 is ssdeep 2.13; nomax and 4b are the two ssdeeper variants; T.\ 3.4.0
and T.\ 3.4.4 are the two 2015 versions of TLSH.

\section{Pairs without a score}

\begin{table}[pos=H]
\centering
\caption{Pairs in error and pairs without a score, per tool, out of \nPairs{} pairs. A pair
has no score when one of its files has no digest.}
\begin{tabular}{lrrr}
\toprule
Tool & Pairs in error & Pairs without a score & Share scored \\
\midrule
ssdeep 2.14.1 & 0 & 0 & 1.0000 \\
ssdeep 2.13 & 0 & 0 & 1.0000 \\
ssdeeper nomax & 0 & 0 & 1.0000 \\
ssdeeper 4b & 0 & 0 & 1.0000 \\
TLSH 5.0.0 & 0 & 294 & 0.9997 \\
TLSH 3.4.0 & 1,339 & 1,339 & 0.9988 \\
TLSH 3.4.4 & 1,339 & 1,339 & 0.9988 \\
sdhash 4.0 & 2,441 & 2,441 & 0.9978 \\
mrsh-v2 & 0 & 0 & 1.0000 \\
LZJD & 0 & 0 & 1.0000 \\
FbHash-E & 0 & 173 & 0.9998 \\
\bottomrule
\end{tabular}
 \end{table}

\section{Measures under every truth}

\small
\begin{longtable}{lccc}
\caption{Measures and 95\% intervals, ranking (i): a judged pair without a score keeps the lowest score. AP: average precision.}\label{tab:s_mesures_i}\\
\toprule
Tool & Measure & 95\% interval & AP \\
\midrule
\endfirsthead
\toprule
Tool & Measure & 95\% interval & AP \\
\midrule
\endhead
\bottomrule
\endfoot
\multicolumn{4}{l}{\emph{Same lineage} (1,113,317 pairs, AUC)} \\
FbHash-E & 0.963 & $[0.962, 0.964]$ & 0.946 \\
mrsh-v2 & 0.925 & $[0.924, 0.926]$ & 0.880 \\
LZJD & 0.913 & $[0.911, 0.915]$ & 0.830 \\
sdhash 4.0 & 0.895 & $[0.891, 0.899]$ & 0.754 \\
TLSH 5.0.0 & 0.869 & $[0.866, 0.871]$ & 0.779 \\
TLSH 3.4.0 & 0.867 & $[0.865, 0.869]$ & 0.778 \\
TLSH 3.4.4 & 0.867 & $[0.865, 0.869]$ & 0.778 \\
ssdeeper 4b & 0.862 & $[0.860, 0.863]$ & 0.822 \\
ssdeeper nomax & 0.773 & $[0.772, 0.774]$ & 0.636 \\
ssdeep 2.14.1 & 0.772 & $[0.771, 0.773]$ & 0.634 \\
ssdeep 2.13 & 0.772 & $[0.771, 0.773]$ & 0.634 \\
\addlinespace
\multicolumn{4}{l}{\emph{Direct descent} (1,099,277 pairs, AUC)} \\
FbHash-E & 0.966 & $[0.965, 0.967]$ & 0.950 \\
mrsh-v2 & 0.930 & $[0.929, 0.931]$ & 0.887 \\
LZJD & 0.919 & $[0.917, 0.921]$ & 0.835 \\
sdhash 4.0 & 0.902 & $[0.897, 0.905]$ & 0.754 \\
TLSH 5.0.0 & 0.875 & $[0.873, 0.878]$ & 0.783 \\
TLSH 3.4.0 & 0.874 & $[0.872, 0.876]$ & 0.783 \\
TLSH 3.4.4 & 0.874 & $[0.872, 0.876]$ & 0.783 \\
ssdeeper 4b & 0.870 & $[0.868, 0.871]$ & 0.830 \\
ssdeeper nomax & 0.782 & $[0.781, 0.783]$ & 0.645 \\
ssdeep 2.14.1 & 0.781 & $[0.780, 0.781]$ & 0.643 \\
ssdeep 2.13 & 0.781 & $[0.780, 0.781]$ & 0.643 \\
\addlinespace
\multicolumn{4}{l}{\emph{Byte-similar (containment $\geq 0.25$)} (1,113,357 pairs, AUC)} \\
FbHash-E & 0.991 & $[0.991, 0.991]$ & 0.939 \\
mrsh-v2 & 0.988 & $[0.987, 0.989]$ & 0.980 \\
sdhash 4.0 & 0.967 & $[0.963, 0.971]$ & 0.813 \\
LZJD & 0.921 & $[0.919, 0.923]$ & 0.790 \\
ssdeeper 4b & 0.876 & $[0.875, 0.877]$ & 0.852 \\
TLSH 3.4.0 & 0.869 & $[0.867, 0.871]$ & 0.729 \\
TLSH 3.4.4 & 0.869 & $[0.867, 0.871]$ & 0.729 \\
TLSH 5.0.0 & 0.869 & $[0.867, 0.871]$ & 0.729 \\
ssdeeper nomax & 0.816 & $[0.815, 0.817]$ & 0.693 \\
ssdeep 2.14.1 & 0.815 & $[0.814, 0.816]$ & 0.692 \\
ssdeep 2.13 & 0.815 & $[0.814, 0.816]$ & 0.692 \\
\addlinespace
\multicolumn{4}{l}{\emph{Byte containment} (1,113,357 pairs, Spearman)} \\
mrsh-v2 & 0.815 & $[0.808, 0.823]$ & -- \\
FbHash-E & 0.755 & $[0.747, 0.763]$ & -- \\
ssdeeper nomax & 0.637 & $[0.630, 0.643]$ & -- \\
ssdeep 2.14.1 & 0.636 & $[0.630, 0.643]$ & -- \\
ssdeep 2.13 & 0.636 & $[0.630, 0.643]$ & -- \\
sdhash 4.0 & 0.571 & $[0.561, 0.582]$ & -- \\
LZJD & 0.534 & $[0.526, 0.542]$ & -- \\
TLSH 3.4.0 & 0.474 & $[0.467, 0.480]$ & -- \\
TLSH 3.4.4 & 0.474 & $[0.467, 0.480]$ & -- \\
TLSH 5.0.0 & 0.473 & $[0.467, 0.480]$ & -- \\
ssdeeper 4b & 0.453 & $[0.446, 0.460]$ & -- \\
\addlinespace
\multicolumn{4}{l}{\emph{Byte resemblance} (1,113,357 pairs, Spearman)} \\
mrsh-v2 & 0.815 & $[0.807, 0.822]$ & -- \\
FbHash-E & 0.762 & $[0.755, 0.770]$ & -- \\
ssdeeper nomax & 0.670 & $[0.664, 0.677]$ & -- \\
ssdeep 2.14.1 & 0.670 & $[0.663, 0.677]$ & -- \\
ssdeep 2.13 & 0.670 & $[0.663, 0.677]$ & -- \\
sdhash 4.0 & 0.569 & $[0.558, 0.579]$ & -- \\
LZJD & 0.556 & $[0.549, 0.564]$ & -- \\
TLSH 3.4.0 & 0.503 & $[0.496, 0.510]$ & -- \\
TLSH 3.4.4 & 0.503 & $[0.496, 0.510]$ & -- \\
TLSH 5.0.0 & 0.503 & $[0.496, 0.509]$ & -- \\
ssdeeper 4b & 0.481 & $[0.474, 0.487]$ & -- \\
\addlinespace
\multicolumn{4}{l}{\emph{Content containment} (1,082,533 pairs, Spearman)} \\
mrsh-v2 & 0.675 & $[0.667, 0.685]$ & -- \\
FbHash-E & 0.631 & $[0.619, 0.643]$ & -- \\
ssdeeper nomax & 0.543 & $[0.537, 0.551]$ & -- \\
ssdeep 2.14.1 & 0.543 & $[0.536, 0.550]$ & -- \\
ssdeep 2.13 & 0.543 & $[0.536, 0.550]$ & -- \\
LZJD & 0.520 & $[0.512, 0.529]$ & -- \\
sdhash 4.0 & 0.446 & $[0.433, 0.459]$ & -- \\
TLSH 3.4.0 & 0.435 & $[0.426, 0.443]$ & -- \\
TLSH 3.4.4 & 0.435 & $[0.426, 0.443]$ & -- \\
TLSH 5.0.0 & 0.434 & $[0.426, 0.443]$ & -- \\
ssdeeper 4b & 0.394 & $[0.386, 0.402]$ & -- \\
\addlinespace
\multicolumn{4}{l}{\emph{Byte containment by construction} (194,079 pairs, Spearman)} \\
mrsh-v2 & 0.345 & $[0.343, 0.347]$ & -- \\
sdhash 4.0 & 0.290 & $[0.288, 0.292]$ & -- \\
ssdeep 2.14.1 & 0.202 & $[0.198, 0.205]$ & -- \\
ssdeep 2.13 & 0.202 & $[0.198, 0.205]$ & -- \\
ssdeeper nomax & 0.200 & $[0.196, 0.203]$ & -- \\
ssdeeper 4b & 0.150 & $[0.147, 0.154]$ & -- \\
FbHash-E & -0.207 & $[-0.210, -0.204]$ & -- \\
LZJD & -0.238 & $[-0.241, -0.236]$ & -- \\
TLSH 3.4.0 & -0.280 & $[-0.283, -0.278]$ & -- \\
TLSH 3.4.4 & -0.280 & $[-0.283, -0.278]$ & -- \\
TLSH 5.0.0 & -0.280 & $[-0.283, -0.278]$ & -- \\
\addlinespace
\multicolumn{4}{l}{\emph{Byte resemblance by construction} (194,079 pairs, Spearman)} \\
TLSH 3.4.0 & 0.954 & $[0.953, 0.954]$ & -- \\
TLSH 3.4.4 & 0.954 & $[0.953, 0.954]$ & -- \\
TLSH 5.0.0 & 0.953 & $[0.953, 0.954]$ & -- \\
FbHash-E & 0.950 & $[0.949, 0.952]$ & -- \\
LZJD & 0.874 & $[0.873, 0.875]$ & -- \\
ssdeeper 4b & 0.741 & $[0.739, 0.743]$ & -- \\
ssdeep 2.14.1 & 0.691 & $[0.689, 0.693]$ & -- \\
ssdeep 2.13 & 0.691 & $[0.689, 0.693]$ & -- \\
ssdeeper nomax & 0.689 & $[0.687, 0.691]$ & -- \\
mrsh-v2 & 0.151 & $[0.146, 0.155]$ & -- \\
sdhash 4.0 & 0.123 & $[0.119, 0.127]$ & -- \\
\addlinespace
\end{longtable}
 \begin{longtable}{lccc}
\caption{Measures and 95\% intervals, ranking (ii): pairs scored by all tools.}\label{tab:s_mesures_ii}\\
\toprule
Tool & Measure & 95\% interval & AP \\
\midrule
\endfirsthead
\toprule
Tool & Measure & 95\% interval & AP \\
\midrule
\endhead
\bottomrule
\endfoot
\multicolumn{4}{l}{\emph{Same lineage} (1,110,718 pairs, AUC)} \\
FbHash-E & 0.964 & $[0.963, 0.965]$ & 0.947 \\
mrsh-v2 & 0.930 & $[0.929, 0.931]$ & 0.888 \\
LZJD & 0.919 & $[0.918, 0.921]$ & 0.836 \\
sdhash 4.0 & 0.906 & $[0.902, 0.910]$ & 0.761 \\
TLSH 5.0.0 & 0.875 & $[0.872, 0.877]$ & 0.784 \\
TLSH 3.4.0 & 0.875 & $[0.872, 0.877]$ & 0.784 \\
TLSH 3.4.4 & 0.875 & $[0.872, 0.877]$ & 0.784 \\
ssdeeper 4b & 0.869 & $[0.867, 0.870]$ & 0.829 \\
ssdeeper nomax & 0.776 & $[0.776, 0.777]$ & 0.640 \\
ssdeep 2.14.1 & 0.775 & $[0.774, 0.776]$ & 0.639 \\
ssdeep 2.13 & 0.775 & $[0.774, 0.776]$ & 0.639 \\
\addlinespace
\multicolumn{4}{l}{\emph{Direct descent} (1,096,988 pairs, AUC)} \\
FbHash-E & 0.967 & $[0.966, 0.968]$ & 0.951 \\
mrsh-v2 & 0.935 & $[0.934, 0.936]$ & 0.895 \\
LZJD & 0.925 & $[0.923, 0.927]$ & 0.841 \\
sdhash 4.0 & 0.912 & $[0.907, 0.915]$ & 0.761 \\
TLSH 5.0.0 & 0.881 & $[0.879, 0.883]$ & 0.789 \\
TLSH 3.4.0 & 0.881 & $[0.879, 0.883]$ & 0.789 \\
TLSH 3.4.4 & 0.881 & $[0.879, 0.883]$ & 0.789 \\
ssdeeper 4b & 0.877 & $[0.875, 0.878]$ & 0.837 \\
ssdeeper nomax & 0.785 & $[0.784, 0.786]$ & 0.650 \\
ssdeep 2.14.1 & 0.784 & $[0.783, 0.785]$ & 0.648 \\
ssdeep 2.13 & 0.784 & $[0.783, 0.785]$ & 0.648 \\
\addlinespace
\multicolumn{4}{l}{\emph{Byte-similar (containment $\geq 0.25$)} (1,110,758 pairs, AUC)} \\
FbHash-E & 0.991 & $[0.991, 0.991]$ & 0.940 \\
mrsh-v2 & 0.989 & $[0.988, 0.989]$ & 0.981 \\
sdhash 4.0 & 0.968 & $[0.964, 0.972]$ & 0.814 \\
LZJD & 0.922 & $[0.920, 0.924]$ & 0.791 \\
ssdeeper 4b & 0.877 & $[0.876, 0.878]$ & 0.853 \\
TLSH 5.0.0 & 0.870 & $[0.868, 0.872]$ & 0.730 \\
TLSH 3.4.0 & 0.870 & $[0.868, 0.872]$ & 0.730 \\
TLSH 3.4.4 & 0.870 & $[0.868, 0.872]$ & 0.730 \\
ssdeeper nomax & 0.816 & $[0.815, 0.817]$ & 0.694 \\
ssdeep 2.14.1 & 0.815 & $[0.815, 0.817]$ & 0.693 \\
ssdeep 2.13 & 0.815 & $[0.815, 0.817]$ & 0.693 \\
\addlinespace
\multicolumn{4}{l}{\emph{Byte containment} (1,110,758 pairs, Spearman)} \\
mrsh-v2 & 0.816 & $[0.808, 0.824]$ & -- \\
FbHash-E & 0.757 & $[0.749, 0.764]$ & -- \\
ssdeeper nomax & 0.637 & $[0.631, 0.644]$ & -- \\
ssdeep 2.14.1 & 0.637 & $[0.630, 0.643]$ & -- \\
ssdeep 2.13 & 0.637 & $[0.630, 0.643]$ & -- \\
sdhash 4.0 & 0.572 & $[0.562, 0.583]$ & -- \\
LZJD & 0.535 & $[0.527, 0.542]$ & -- \\
TLSH 5.0.0 & 0.474 & $[0.467, 0.480]$ & -- \\
TLSH 3.4.0 & 0.474 & $[0.467, 0.480]$ & -- \\
TLSH 3.4.4 & 0.474 & $[0.467, 0.480]$ & -- \\
ssdeeper 4b & 0.453 & $[0.446, 0.460]$ & -- \\
\addlinespace
\multicolumn{4}{l}{\emph{Byte resemblance} (1,110,758 pairs, Spearman)} \\
mrsh-v2 & 0.815 & $[0.808, 0.823]$ & -- \\
FbHash-E & 0.764 & $[0.756, 0.772]$ & -- \\
ssdeeper nomax & 0.671 & $[0.664, 0.678]$ & -- \\
ssdeep 2.14.1 & 0.670 & $[0.664, 0.677]$ & -- \\
ssdeep 2.13 & 0.670 & $[0.664, 0.677]$ & -- \\
sdhash 4.0 & 0.570 & $[0.559, 0.580]$ & -- \\
LZJD & 0.557 & $[0.550, 0.564]$ & -- \\
TLSH 5.0.0 & 0.504 & $[0.497, 0.510]$ & -- \\
TLSH 3.4.0 & 0.504 & $[0.497, 0.510]$ & -- \\
TLSH 3.4.4 & 0.504 & $[0.497, 0.510]$ & -- \\
ssdeeper 4b & 0.481 & $[0.475, 0.488]$ & -- \\
\addlinespace
\multicolumn{4}{l}{\emph{Content containment} (1,079,971 pairs, Spearman)} \\
mrsh-v2 & 0.676 & $[0.667, 0.686]$ & -- \\
FbHash-E & 0.633 & $[0.621, 0.645]$ & -- \\
ssdeeper nomax & 0.544 & $[0.537, 0.551]$ & -- \\
ssdeep 2.14.1 & 0.543 & $[0.536, 0.550]$ & -- \\
ssdeep 2.13 & 0.543 & $[0.536, 0.550]$ & -- \\
LZJD & 0.520 & $[0.512, 0.529]$ & -- \\
sdhash 4.0 & 0.446 & $[0.434, 0.459]$ & -- \\
TLSH 5.0.0 & 0.434 & $[0.426, 0.443]$ & -- \\
TLSH 3.4.0 & 0.434 & $[0.426, 0.443]$ & -- \\
TLSH 3.4.4 & 0.434 & $[0.426, 0.443]$ & -- \\
ssdeeper 4b & 0.394 & $[0.386, 0.402]$ & -- \\
\addlinespace
\multicolumn{4}{l}{\emph{Byte containment by construction} (191,514 pairs, Spearman)} \\
mrsh-v2 & 0.356 & $[0.354, 0.358]$ & -- \\
sdhash 4.0 & 0.304 & $[0.301, 0.306]$ & -- \\
ssdeep 2.14.1 & 0.208 & $[0.204, 0.211]$ & -- \\
ssdeep 2.13 & 0.208 & $[0.204, 0.211]$ & -- \\
ssdeeper nomax & 0.206 & $[0.203, 0.209]$ & -- \\
ssdeeper 4b & 0.160 & $[0.157, 0.164]$ & -- \\
FbHash-E & -0.205 & $[-0.208, -0.202]$ & -- \\
LZJD & -0.236 & $[-0.239, -0.234]$ & -- \\
TLSH 5.0.0 & -0.280 & $[-0.282, -0.277]$ & -- \\
TLSH 3.4.0 & -0.280 & $[-0.282, -0.277]$ & -- \\
TLSH 3.4.4 & -0.280 & $[-0.282, -0.277]$ & -- \\
\addlinespace
\multicolumn{4}{l}{\emph{Byte resemblance by construction} (191,514 pairs, Spearman)} \\
TLSH 5.0.0 & 0.952 & $[0.952, 0.953]$ & -- \\
TLSH 3.4.0 & 0.952 & $[0.952, 0.953]$ & -- \\
TLSH 3.4.4 & 0.952 & $[0.952, 0.953]$ & -- \\
FbHash-E & 0.949 & $[0.947, 0.951]$ & -- \\
LZJD & 0.869 & $[0.868, 0.870]$ & -- \\
ssdeeper 4b & 0.732 & $[0.730, 0.733]$ & -- \\
ssdeep 2.14.1 & 0.685 & $[0.683, 0.687]$ & -- \\
ssdeep 2.13 & 0.685 & $[0.683, 0.687]$ & -- \\
ssdeeper nomax & 0.683 & $[0.681, 0.685]$ & -- \\
mrsh-v2 & 0.119 & $[0.116, 0.123]$ & -- \\
sdhash 4.0 & 0.089 & $[0.085, 0.092]$ & -- \\
\addlinespace
\end{longtable}
 \begin{longtable}{lccc}
\caption{Detection rate at a target false-positive rate of $10^{-3}$, threshold calibrated by two-fold cross-validation over originals. TLSH thresholds are negated distances.}\label{tab:s_tpr}\\
\toprule
Tool & TPR & Realised FPR & Thresholds (two folds) \\
\midrule
\endfirsthead
\toprule
Tool & TPR & Realised FPR & Thresholds (two folds) \\
\midrule
\endhead
\bottomrule
\endfoot
\multicolumn{4}{l}{\emph{Same lineage}} \\
ssdeep 2.14.1 & 0.539 & 0.0009 & 32, 32 \\
ssdeep 2.13 & 0.539 & 0.0009 & 32, 32 \\
ssdeeper nomax & 0.547 & 0.0007 & 0, 0 \\
ssdeeper 4b & 0.647 & 0.0009 & 36, 34 \\
TLSH 5.0.0 & 0.410 & 0.0010 & -88, -83 \\
TLSH 3.4.0 & 0.410 & 0.0010 & -88, -83 \\
TLSH 3.4.4 & 0.410 & 0.0010 & -88, -83 \\
sdhash 4.0 & 0.000 & 0.0000 & 100, 100 \\
mrsh-v2 & 0.844 & 0.0009 & 7, 6 \\
LZJD & 0.543 & 0.0010 & 24, 24 \\
FbHash-E & 0.702 & 0.0010 & 50, 49 \\
\addlinespace
\multicolumn{4}{l}{\emph{Direct descent}} \\
ssdeep 2.14.1 & 0.556 & 0.0009 & 32, 32 \\
ssdeep 2.13 & 0.556 & 0.0009 & 32, 32 \\
ssdeeper nomax & 0.564 & 0.0007 & 0, 0 \\
ssdeeper 4b & 0.665 & 0.0009 & 36, 34 \\
TLSH 5.0.0 & 0.425 & 0.0010 & -88, -83 \\
TLSH 3.4.0 & 0.425 & 0.0010 & -88, -83 \\
TLSH 3.4.4 & 0.425 & 0.0010 & -88, -83 \\
sdhash 4.0 & 0.000 & 0.0000 & 100, 100 \\
mrsh-v2 & 0.855 & 0.0009 & 7, 6 \\
LZJD & 0.560 & 0.0010 & 24, 24 \\
FbHash-E & 0.718 & 0.0010 & 50, 49 \\
\addlinespace
\multicolumn{4}{l}{\emph{Byte-similar (containment $\geq 0.25$)}} \\
ssdeep 2.14.1 & 0.594 & 0.0010 & 46, 46 \\
ssdeep 2.13 & 0.594 & 0.0010 & 46, 46 \\
ssdeeper nomax & 0.569 & 0.0009 & 52, 52 \\
ssdeeper 4b & 0.555 & 0.0010 & 60, 61 \\
TLSH 5.0.0 & 0.137 & 0.0008 & -4, -3 \\
TLSH 3.4.0 & 0.137 & 0.0008 & -4, -3 \\
TLSH 3.4.4 & 0.137 & 0.0008 & -4, -3 \\
sdhash 4.0 & 0.000 & 0.0000 & 100, 100 \\
mrsh-v2 & 0.904 & 0.0010 & 40, 41 \\
LZJD & 0.167 & 0.0009 & 68, 68 \\
FbHash-E & 0.251 & 0.0009 & 97, 97 \\
\addlinespace
\end{longtable}
 
\begin{table}[pos=H]
\centering
\caption{Uncertainty of the detection rate at a false-positive rate of $10^{-3}$ (same
lineage; descriptive analysis, not preregistered). 95\% interval: percentiles over the 1,000
resamples of originals of the inference, with the partition and the thresholds of the article
fixed. Min and max: over the partitions of the originals into two folds drawn with other
seeds.}
\label{tab:s_tpr_unc}
\begin{tabular}{lrrrr}
\toprule
Tool & TPR & 95\% interval & \multicolumn{2}{c}{Over 50 partitions} \\
 & & (originals) & min & max \\
\midrule
mrsh-v2 & 0.844 & [0.842, 0.846] & 0.843 & 0.845 \\
FbHash-E & 0.702 & [0.700, 0.703] & 0.697 & 0.714 \\
ssdeeper 4b & 0.647 & [0.645, 0.649] & 0.647 & 0.657 \\
ssdeeper nomax & 0.547 & [0.545, 0.548] & 0.547 & 0.547 \\
LZJD & 0.543 & [0.541, 0.544] & 0.538 & 0.543 \\
ssdeep 2.14.1 & 0.539 & [0.537, 0.540] & 0.537 & 0.541 \\
ssdeep 2.13 & 0.539 & [0.537, 0.540] & 0.537 & 0.541 \\
TLSH 5.0.0 & 0.410 & [0.409, 0.411] & 0.410 & 0.414 \\
TLSH 3.4.0 & 0.410 & [0.409, 0.411] & 0.410 & 0.414 \\
TLSH 3.4.4 & 0.410 & [0.409, 0.411] & 0.410 & 0.414 \\
sdhash 4.0 & 0.000 & [0.000, 0.000] & 0.000 & 0.000 \\
\bottomrule
\end{tabular}
 \end{table}

\section{Sensitivity to the chunk size}

\begin{longtable}{lcccccc}
\caption{Sensitivity (a): Spearman's correlation with the byte containment (C) and resemblance (R) computed with chunks of 128, 256 (primary) and 512 bytes.}\label{tab:s_cdc}\\
\toprule
Tool & C 128 & C 256 & C 512 & R 128 & R 256 & R 512 \\
\midrule
\endfirsthead
\toprule
Tool & C 128 & C 256 & C 512 & R 128 & R 256 & R 512 \\
\midrule
\endhead
\bottomrule
\endfoot
ssdeep 2.14.1 & 0.609 & 0.636 & 0.692 & 0.640 & 0.670 & 0.727 \\
ssdeep 2.13 & 0.609 & 0.636 & 0.692 & 0.640 & 0.670 & 0.727 \\
ssdeeper nomax & 0.609 & 0.637 & 0.695 & 0.641 & 0.670 & 0.730 \\
ssdeeper 4b & 0.429 & 0.453 & 0.481 & 0.462 & 0.481 & 0.503 \\
TLSH 5.0.0 & 0.463 & 0.473 & 0.484 & 0.500 & 0.503 & 0.507 \\
TLSH 3.4.0 & 0.463 & 0.474 & 0.484 & 0.500 & 0.503 & 0.507 \\
TLSH 3.4.4 & 0.463 & 0.474 & 0.484 & 0.500 & 0.503 & 0.507 \\
sdhash 4.0 & 0.558 & 0.571 & 0.629 & 0.553 & 0.569 & 0.629 \\
mrsh-v2 & 0.780 & 0.815 & 0.888 & 0.779 & 0.815 & 0.888 \\
LZJD & 0.533 & 0.534 & 0.541 & 0.562 & 0.556 & 0.558 \\
FbHash-E & 0.761 & 0.755 & 0.720 & 0.770 & 0.762 & 0.727 \\
\end{longtable}
 
\section{Inversions and predictions}

\begin{landscape}\setlength{\tabcolsep}{4pt}
\footnotesize
\begin{longtable}{ll>{\raggedright\arraybackslash}p{3.7cm}l>{\raggedright\arraybackslash}p{3.7cm}l}
\caption{The 117 substantial inversions (ranking (i), Holm over 275 comparisons).}\label{tab:s_inversions}\\
\toprule
X & Y & Truth 1 & X $-$ Y, 95\% interval & Truth 2 & X $-$ Y, 95\% interval \\
\midrule
\endfirsthead
\toprule
X & Y & Truth 1 & X $-$ Y, 95\% interval & Truth 2 & X $-$ Y, 95\% interval \\
\midrule
\endhead
\bottomrule
\endfoot
FbHash-E & mrsh-v2 & Same lineage & $+0.038$ $[0.037, 0.039]$ & Byte containment & $-0.060$ $[-0.073, -0.048]$ \\
LZJD & sdhash 4.0 & Same lineage & $+0.018$ $[0.014, 0.023]$ & Byte containment & $-0.037$ $[-0.051, -0.022]$ \\
LZJD & ssdeep 2.14.1 & Same lineage & $+0.141$ $[0.139, 0.143]$ & Byte containment & $-0.102$ $[-0.110, -0.095]$ \\
LZJD & ssdeep 2.13 & Same lineage & $+0.141$ $[0.139, 0.143]$ & Byte containment & $-0.102$ $[-0.110, -0.095]$ \\
LZJD & ssdeeper nomax & Same lineage & $+0.140$ $[0.138, 0.142]$ & Byte containment & $-0.102$ $[-0.110, -0.095]$ \\
sdhash 4.0 & ssdeep 2.14.1 & Same lineage & $+0.123$ $[0.119, 0.127]$ & Byte containment & $-0.065$ $[-0.075, -0.055]$ \\
sdhash 4.0 & ssdeep 2.13 & Same lineage & $+0.123$ $[0.119, 0.127]$ & Byte containment & $-0.065$ $[-0.075, -0.055]$ \\
sdhash 4.0 & ssdeeper nomax & Same lineage & $+0.122$ $[0.118, 0.126]$ & Byte containment & $-0.066$ $[-0.075, -0.055]$ \\
ssdeep 2.14.1 & ssdeeper 4b & Same lineage & $-0.090$ $[-0.091, -0.088]$ & Byte containment & $+0.183$ $[0.177, 0.189]$ \\
ssdeep 2.14.1 & TLSH 5.0.0 & Same lineage & $-0.097$ $[-0.099, -0.094]$ & Byte containment & $+0.163$ $[0.156, 0.171]$ \\
ssdeep 2.14.1 & TLSH 3.4.0 & Same lineage & $-0.095$ $[-0.097, -0.092]$ & Byte containment & $+0.163$ $[0.155, 0.171]$ \\
ssdeep 2.14.1 & TLSH 3.4.4 & Same lineage & $-0.095$ $[-0.097, -0.092]$ & Byte containment & $+0.163$ $[0.155, 0.171]$ \\
ssdeep 2.13 & ssdeeper 4b & Same lineage & $-0.090$ $[-0.091, -0.088]$ & Byte containment & $+0.183$ $[0.177, 0.189]$ \\
ssdeep 2.13 & TLSH 5.0.0 & Same lineage & $-0.097$ $[-0.099, -0.094]$ & Byte containment & $+0.163$ $[0.156, 0.171]$ \\
ssdeep 2.13 & TLSH 3.4.0 & Same lineage & $-0.095$ $[-0.097, -0.092]$ & Byte containment & $+0.163$ $[0.155, 0.171]$ \\
ssdeep 2.13 & TLSH 3.4.4 & Same lineage & $-0.095$ $[-0.097, -0.092]$ & Byte containment & $+0.163$ $[0.155, 0.171]$ \\
ssdeeper 4b & ssdeeper nomax & Same lineage & $+0.088$ $[0.087, 0.090]$ & Byte containment & $-0.183$ $[-0.190, -0.177]$ \\
ssdeeper nomax & TLSH 5.0.0 & Same lineage & $-0.095$ $[-0.098, -0.093]$ & Byte containment & $+0.163$ $[0.156, 0.171]$ \\
ssdeeper nomax & TLSH 3.4.0 & Same lineage & $-0.094$ $[-0.096, -0.091]$ & Byte containment & $+0.163$ $[0.156, 0.171]$ \\
ssdeeper nomax & TLSH 3.4.4 & Same lineage & $-0.094$ $[-0.096, -0.091]$ & Byte containment & $+0.163$ $[0.156, 0.171]$ \\
FbHash-E & mrsh-v2 & Same lineage & $+0.038$ $[0.037, 0.039]$ & Byte resemblance & $-0.052$ $[-0.064, -0.041]$ \\
LZJD & ssdeep 2.14.1 & Same lineage & $+0.141$ $[0.139, 0.143]$ & Byte resemblance & $-0.113$ $[-0.121, -0.106]$ \\
LZJD & ssdeep 2.13 & Same lineage & $+0.141$ $[0.139, 0.143]$ & Byte resemblance & $-0.113$ $[-0.121, -0.106]$ \\
LZJD & ssdeeper nomax & Same lineage & $+0.140$ $[0.138, 0.142]$ & Byte resemblance & $-0.114$ $[-0.122, -0.106]$ \\
sdhash 4.0 & ssdeep 2.14.1 & Same lineage & $+0.123$ $[0.119, 0.127]$ & Byte resemblance & $-0.101$ $[-0.112, -0.091]$ \\
sdhash 4.0 & ssdeep 2.13 & Same lineage & $+0.123$ $[0.119, 0.127]$ & Byte resemblance & $-0.101$ $[-0.112, -0.091]$ \\
sdhash 4.0 & ssdeeper nomax & Same lineage & $+0.122$ $[0.118, 0.126]$ & Byte resemblance & $-0.102$ $[-0.112, -0.091]$ \\
ssdeep 2.14.1 & ssdeeper 4b & Same lineage & $-0.090$ $[-0.091, -0.088]$ & Byte resemblance & $+0.189$ $[0.183, 0.196]$ \\
ssdeep 2.14.1 & TLSH 5.0.0 & Same lineage & $-0.097$ $[-0.099, -0.094]$ & Byte resemblance & $+0.167$ $[0.159, 0.175]$ \\
ssdeep 2.14.1 & TLSH 3.4.0 & Same lineage & $-0.095$ $[-0.097, -0.092]$ & Byte resemblance & $+0.167$ $[0.159, 0.175]$ \\
ssdeep 2.14.1 & TLSH 3.4.4 & Same lineage & $-0.095$ $[-0.097, -0.092]$ & Byte resemblance & $+0.167$ $[0.159, 0.175]$ \\
ssdeep 2.13 & ssdeeper 4b & Same lineage & $-0.090$ $[-0.091, -0.088]$ & Byte resemblance & $+0.189$ $[0.183, 0.196]$ \\
ssdeep 2.13 & TLSH 5.0.0 & Same lineage & $-0.097$ $[-0.099, -0.094]$ & Byte resemblance & $+0.167$ $[0.159, 0.175]$ \\
ssdeep 2.13 & TLSH 3.4.0 & Same lineage & $-0.095$ $[-0.097, -0.092]$ & Byte resemblance & $+0.167$ $[0.159, 0.175]$ \\
ssdeep 2.13 & TLSH 3.4.4 & Same lineage & $-0.095$ $[-0.097, -0.092]$ & Byte resemblance & $+0.167$ $[0.159, 0.175]$ \\
ssdeeper 4b & ssdeeper nomax & Same lineage & $+0.088$ $[0.087, 0.090]$ & Byte resemblance & $-0.190$ $[-0.196, -0.183]$ \\
ssdeeper nomax & TLSH 5.0.0 & Same lineage & $-0.095$ $[-0.098, -0.093]$ & Byte resemblance & $+0.167$ $[0.159, 0.176]$ \\
ssdeeper nomax & TLSH 3.4.0 & Same lineage & $-0.094$ $[-0.096, -0.091]$ & Byte resemblance & $+0.167$ $[0.159, 0.175]$ \\
ssdeeper nomax & TLSH 3.4.4 & Same lineage & $-0.094$ $[-0.096, -0.091]$ & Byte resemblance & $+0.167$ $[0.159, 0.175]$ \\
FbHash-E & mrsh-v2 & Same lineage & $+0.038$ $[0.037, 0.039]$ & Content containment & $-0.044$ $[-0.057, -0.031]$ \\
LZJD & ssdeep 2.14.1 & Same lineage & $+0.141$ $[0.139, 0.143]$ & Content containment & $-0.023$ $[-0.034, -0.013]$ \\
LZJD & ssdeep 2.13 & Same lineage & $+0.141$ $[0.139, 0.143]$ & Content containment & $-0.023$ $[-0.034, -0.013]$ \\
LZJD & ssdeeper nomax & Same lineage & $+0.140$ $[0.138, 0.142]$ & Content containment & $-0.023$ $[-0.034, -0.013]$ \\
sdhash 4.0 & ssdeep 2.14.1 & Same lineage & $+0.123$ $[0.119, 0.127]$ & Content containment & $-0.097$ $[-0.108, -0.087]$ \\
sdhash 4.0 & ssdeep 2.13 & Same lineage & $+0.123$ $[0.119, 0.127]$ & Content containment & $-0.097$ $[-0.108, -0.087]$ \\
sdhash 4.0 & ssdeeper nomax & Same lineage & $+0.122$ $[0.118, 0.126]$ & Content containment & $-0.098$ $[-0.108, -0.087]$ \\
ssdeep 2.14.1 & ssdeeper 4b & Same lineage & $-0.090$ $[-0.091, -0.088]$ & Content containment & $+0.149$ $[0.141, 0.157]$ \\
ssdeep 2.14.1 & TLSH 5.0.0 & Same lineage & $-0.097$ $[-0.099, -0.094]$ & Content containment & $+0.109$ $[0.100, 0.117]$ \\
ssdeep 2.14.1 & TLSH 3.4.0 & Same lineage & $-0.095$ $[-0.097, -0.092]$ & Content containment & $+0.108$ $[0.100, 0.117]$ \\
ssdeep 2.14.1 & TLSH 3.4.4 & Same lineage & $-0.095$ $[-0.097, -0.092]$ & Content containment & $+0.108$ $[0.100, 0.117]$ \\
ssdeep 2.13 & ssdeeper 4b & Same lineage & $-0.090$ $[-0.091, -0.088]$ & Content containment & $+0.149$ $[0.141, 0.157]$ \\
ssdeep 2.13 & TLSH 5.0.0 & Same lineage & $-0.097$ $[-0.099, -0.094]$ & Content containment & $+0.109$ $[0.100, 0.117]$ \\
ssdeep 2.13 & TLSH 3.4.0 & Same lineage & $-0.095$ $[-0.097, -0.092]$ & Content containment & $+0.108$ $[0.100, 0.117]$ \\
ssdeep 2.13 & TLSH 3.4.4 & Same lineage & $-0.095$ $[-0.097, -0.092]$ & Content containment & $+0.108$ $[0.100, 0.117]$ \\
ssdeeper 4b & ssdeeper nomax & Same lineage & $+0.088$ $[0.087, 0.090]$ & Content containment & $-0.150$ $[-0.157, -0.142]$ \\
ssdeeper nomax & TLSH 5.0.0 & Same lineage & $-0.095$ $[-0.098, -0.093]$ & Content containment & $+0.109$ $[0.100, 0.118]$ \\
ssdeeper nomax & TLSH 3.4.0 & Same lineage & $-0.094$ $[-0.096, -0.091]$ & Content containment & $+0.109$ $[0.100, 0.118]$ \\
ssdeeper nomax & TLSH 3.4.4 & Same lineage & $-0.094$ $[-0.096, -0.091]$ & Content containment & $+0.109$ $[0.100, 0.118]$ \\
FbHash-E & mrsh-v2 & Direct descent & $+0.036$ $[0.035, 0.037]$ & Byte containment & $-0.060$ $[-0.073, -0.048]$ \\
LZJD & sdhash 4.0 & Direct descent & $+0.017$ $[0.013, 0.022]$ & Byte containment & $-0.037$ $[-0.051, -0.022]$ \\
LZJD & ssdeep 2.14.1 & Direct descent & $+0.138$ $[0.136, 0.140]$ & Byte containment & $-0.102$ $[-0.110, -0.095]$ \\
LZJD & ssdeep 2.13 & Direct descent & $+0.138$ $[0.136, 0.140]$ & Byte containment & $-0.102$ $[-0.110, -0.095]$ \\
LZJD & ssdeeper nomax & Direct descent & $+0.137$ $[0.135, 0.139]$ & Byte containment & $-0.102$ $[-0.110, -0.095]$ \\
sdhash 4.0 & ssdeep 2.14.1 & Direct descent & $+0.121$ $[0.117, 0.125]$ & Byte containment & $-0.065$ $[-0.075, -0.055]$ \\
sdhash 4.0 & ssdeep 2.13 & Direct descent & $+0.121$ $[0.117, 0.125]$ & Byte containment & $-0.065$ $[-0.075, -0.055]$ \\
sdhash 4.0 & ssdeeper nomax & Direct descent & $+0.120$ $[0.116, 0.124]$ & Byte containment & $-0.066$ $[-0.075, -0.055]$ \\
ssdeep 2.14.1 & ssdeeper 4b & Direct descent & $-0.089$ $[-0.091, -0.088]$ & Byte containment & $+0.183$ $[0.177, 0.189]$ \\
ssdeep 2.14.1 & TLSH 5.0.0 & Direct descent & $-0.095$ $[-0.097, -0.093]$ & Byte containment & $+0.163$ $[0.156, 0.171]$ \\
ssdeep 2.14.1 & TLSH 3.4.0 & Direct descent & $-0.093$ $[-0.095, -0.091]$ & Byte containment & $+0.163$ $[0.155, 0.171]$ \\
ssdeep 2.14.1 & TLSH 3.4.4 & Direct descent & $-0.093$ $[-0.095, -0.091]$ & Byte containment & $+0.163$ $[0.155, 0.171]$ \\
ssdeep 2.13 & ssdeeper 4b & Direct descent & $-0.089$ $[-0.091, -0.088]$ & Byte containment & $+0.183$ $[0.177, 0.189]$ \\
ssdeep 2.13 & TLSH 5.0.0 & Direct descent & $-0.095$ $[-0.097, -0.093]$ & Byte containment & $+0.163$ $[0.156, 0.171]$ \\
ssdeep 2.13 & TLSH 3.4.0 & Direct descent & $-0.093$ $[-0.095, -0.091]$ & Byte containment & $+0.163$ $[0.155, 0.171]$ \\
ssdeep 2.13 & TLSH 3.4.4 & Direct descent & $-0.093$ $[-0.095, -0.091]$ & Byte containment & $+0.163$ $[0.155, 0.171]$ \\
ssdeeper 4b & ssdeeper nomax & Direct descent & $+0.088$ $[0.086, 0.089]$ & Byte containment & $-0.183$ $[-0.190, -0.177]$ \\
ssdeeper nomax & TLSH 5.0.0 & Direct descent & $-0.094$ $[-0.096, -0.091]$ & Byte containment & $+0.163$ $[0.156, 0.171]$ \\
ssdeeper nomax & TLSH 3.4.0 & Direct descent & $-0.092$ $[-0.094, -0.090]$ & Byte containment & $+0.163$ $[0.156, 0.171]$ \\
ssdeeper nomax & TLSH 3.4.4 & Direct descent & $-0.092$ $[-0.094, -0.090]$ & Byte containment & $+0.163$ $[0.156, 0.171]$ \\
FbHash-E & mrsh-v2 & Direct descent & $+0.036$ $[0.035, 0.037]$ & Byte resemblance & $-0.052$ $[-0.064, -0.041]$ \\
LZJD & ssdeep 2.14.1 & Direct descent & $+0.138$ $[0.136, 0.140]$ & Byte resemblance & $-0.113$ $[-0.121, -0.106]$ \\
LZJD & ssdeep 2.13 & Direct descent & $+0.138$ $[0.136, 0.140]$ & Byte resemblance & $-0.113$ $[-0.121, -0.106]$ \\
LZJD & ssdeeper nomax & Direct descent & $+0.137$ $[0.135, 0.139]$ & Byte resemblance & $-0.114$ $[-0.122, -0.106]$ \\
sdhash 4.0 & ssdeep 2.14.1 & Direct descent & $+0.121$ $[0.117, 0.125]$ & Byte resemblance & $-0.101$ $[-0.112, -0.091]$ \\
sdhash 4.0 & ssdeep 2.13 & Direct descent & $+0.121$ $[0.117, 0.125]$ & Byte resemblance & $-0.101$ $[-0.112, -0.091]$ \\
sdhash 4.0 & ssdeeper nomax & Direct descent & $+0.120$ $[0.116, 0.124]$ & Byte resemblance & $-0.102$ $[-0.112, -0.091]$ \\
ssdeep 2.14.1 & ssdeeper 4b & Direct descent & $-0.089$ $[-0.091, -0.088]$ & Byte resemblance & $+0.189$ $[0.183, 0.196]$ \\
ssdeep 2.14.1 & TLSH 5.0.0 & Direct descent & $-0.095$ $[-0.097, -0.093]$ & Byte resemblance & $+0.167$ $[0.159, 0.175]$ \\
ssdeep 2.14.1 & TLSH 3.4.0 & Direct descent & $-0.093$ $[-0.095, -0.091]$ & Byte resemblance & $+0.167$ $[0.159, 0.175]$ \\
ssdeep 2.14.1 & TLSH 3.4.4 & Direct descent & $-0.093$ $[-0.095, -0.091]$ & Byte resemblance & $+0.167$ $[0.159, 0.175]$ \\
ssdeep 2.13 & ssdeeper 4b & Direct descent & $-0.089$ $[-0.091, -0.088]$ & Byte resemblance & $+0.189$ $[0.183, 0.196]$ \\
ssdeep 2.13 & TLSH 5.0.0 & Direct descent & $-0.095$ $[-0.097, -0.093]$ & Byte resemblance & $+0.167$ $[0.159, 0.175]$ \\
ssdeep 2.13 & TLSH 3.4.0 & Direct descent & $-0.093$ $[-0.095, -0.091]$ & Byte resemblance & $+0.167$ $[0.159, 0.175]$ \\
ssdeep 2.13 & TLSH 3.4.4 & Direct descent & $-0.093$ $[-0.095, -0.091]$ & Byte resemblance & $+0.167$ $[0.159, 0.175]$ \\
ssdeeper 4b & ssdeeper nomax & Direct descent & $+0.088$ $[0.086, 0.089]$ & Byte resemblance & $-0.190$ $[-0.196, -0.183]$ \\
ssdeeper nomax & TLSH 5.0.0 & Direct descent & $-0.094$ $[-0.096, -0.091]$ & Byte resemblance & $+0.167$ $[0.159, 0.176]$ \\
ssdeeper nomax & TLSH 3.4.0 & Direct descent & $-0.092$ $[-0.094, -0.090]$ & Byte resemblance & $+0.167$ $[0.159, 0.175]$ \\
ssdeeper nomax & TLSH 3.4.4 & Direct descent & $-0.092$ $[-0.094, -0.090]$ & Byte resemblance & $+0.167$ $[0.159, 0.175]$ \\
FbHash-E & mrsh-v2 & Direct descent & $+0.036$ $[0.035, 0.037]$ & Content containment & $-0.044$ $[-0.057, -0.031]$ \\
LZJD & ssdeep 2.14.1 & Direct descent & $+0.138$ $[0.136, 0.140]$ & Content containment & $-0.023$ $[-0.034, -0.013]$ \\
LZJD & ssdeep 2.13 & Direct descent & $+0.138$ $[0.136, 0.140]$ & Content containment & $-0.023$ $[-0.034, -0.013]$ \\
LZJD & ssdeeper nomax & Direct descent & $+0.137$ $[0.135, 0.139]$ & Content containment & $-0.023$ $[-0.034, -0.013]$ \\
sdhash 4.0 & ssdeep 2.14.1 & Direct descent & $+0.121$ $[0.117, 0.125]$ & Content containment & $-0.097$ $[-0.108, -0.087]$ \\
sdhash 4.0 & ssdeep 2.13 & Direct descent & $+0.121$ $[0.117, 0.125]$ & Content containment & $-0.097$ $[-0.108, -0.087]$ \\
sdhash 4.0 & ssdeeper nomax & Direct descent & $+0.120$ $[0.116, 0.124]$ & Content containment & $-0.098$ $[-0.108, -0.087]$ \\
ssdeep 2.14.1 & ssdeeper 4b & Direct descent & $-0.089$ $[-0.091, -0.088]$ & Content containment & $+0.149$ $[0.141, 0.157]$ \\
ssdeep 2.14.1 & TLSH 5.0.0 & Direct descent & $-0.095$ $[-0.097, -0.093]$ & Content containment & $+0.109$ $[0.100, 0.117]$ \\
ssdeep 2.14.1 & TLSH 3.4.0 & Direct descent & $-0.093$ $[-0.095, -0.091]$ & Content containment & $+0.108$ $[0.100, 0.117]$ \\
ssdeep 2.14.1 & TLSH 3.4.4 & Direct descent & $-0.093$ $[-0.095, -0.091]$ & Content containment & $+0.108$ $[0.100, 0.117]$ \\
ssdeep 2.13 & ssdeeper 4b & Direct descent & $-0.089$ $[-0.091, -0.088]$ & Content containment & $+0.149$ $[0.141, 0.157]$ \\
ssdeep 2.13 & TLSH 5.0.0 & Direct descent & $-0.095$ $[-0.097, -0.093]$ & Content containment & $+0.109$ $[0.100, 0.117]$ \\
ssdeep 2.13 & TLSH 3.4.0 & Direct descent & $-0.093$ $[-0.095, -0.091]$ & Content containment & $+0.108$ $[0.100, 0.117]$ \\
ssdeep 2.13 & TLSH 3.4.4 & Direct descent & $-0.093$ $[-0.095, -0.091]$ & Content containment & $+0.108$ $[0.100, 0.117]$ \\
ssdeeper 4b & ssdeeper nomax & Direct descent & $+0.088$ $[0.086, 0.089]$ & Content containment & $-0.150$ $[-0.157, -0.142]$ \\
ssdeeper nomax & TLSH 5.0.0 & Direct descent & $-0.094$ $[-0.096, -0.091]$ & Content containment & $+0.109$ $[0.100, 0.118]$ \\
ssdeeper nomax & TLSH 3.4.0 & Direct descent & $-0.092$ $[-0.094, -0.090]$ & Content containment & $+0.109$ $[0.100, 0.118]$ \\
ssdeeper nomax & TLSH 3.4.4 & Direct descent & $-0.092$ $[-0.094, -0.090]$ & Content containment & $+0.109$ $[0.100, 0.118]$ \\
LZJD & sdhash 4.0 & Byte containment & $-0.037$ $[-0.051, -0.022]$ & Content containment & $+0.074$ $[0.057, 0.092]$ \\
\end{longtable}
 \end{landscape}
\small
\begin{longtable}{ll>{\raggedright\arraybackslash}p{3.2cm}r>{\raggedright\arraybackslash}p{3.2cm}r}
\caption{Pilot inversions not reproduced on the main dataset (differences observed on the pilot).}\label{tab:s_predictions}\\
\toprule
X & Y & Truth 1 & X $-$ Y (pilot) & Truth 2 & X $-$ Y (pilot) \\
\midrule
\endfirsthead
\toprule
X & Y & Truth 1 & X $-$ Y (pilot) & Truth 2 & X $-$ Y (pilot) \\
\midrule
\endhead
\bottomrule
\endfoot
FbHash-E & sdhash 4.0 & Same lineage & $+0.050$ & Byte containment & $-0.021$ \\
FbHash-E & sdhash 4.0 & Same lineage & $+0.050$ & Content containment & $-0.038$ \\
FbHash-E & sdhash 4.0 & Direct descent & $+0.047$ & Byte containment & $-0.021$ \\
FbHash-E & sdhash 4.0 & Direct descent & $+0.047$ & Content containment & $-0.038$ \\
FbHash-E & sdhash 4.0 & Byte containment & $-0.021$ & Byte resemblance & $+0.059$ \\
FbHash-E & sdhash 4.0 & Byte resemblance & $+0.059$ & Content containment & $-0.038$ \\
\end{longtable}
 \begin{longtable}{ll>{\raggedright\arraybackslash}p{3.2cm}r>{\raggedright\arraybackslash}p{3.2cm}r}
\caption{Substantial inversions of the main dataset that were not among the pilot's.}\label{tab:s_nouvelles}\\
\toprule
X & Y & Truth 1 & X $-$ Y & Truth 2 & X $-$ Y \\
\midrule
\endfirsthead
\toprule
X & Y & Truth 1 & X $-$ Y & Truth 2 & X $-$ Y \\
\midrule
\endhead
\bottomrule
\endfoot
LZJD & sdhash 4.0 & Byte containment & $-0.037$ & Content containment & $+0.074$ \\
LZJD & sdhash 4.0 & Direct descent & $+0.017$ & Byte containment & $-0.037$ \\
sdhash 4.0 & ssdeep 2.14.1 & Direct descent & $+0.121$ & Byte containment & $-0.065$ \\
sdhash 4.0 & ssdeep 2.13 & Direct descent & $+0.121$ & Byte containment & $-0.065$ \\
sdhash 4.0 & ssdeeper nomax & Direct descent & $+0.120$ & Byte containment & $-0.066$ \\
LZJD & sdhash 4.0 & Same lineage & $+0.018$ & Byte containment & $-0.037$ \\
sdhash 4.0 & ssdeep 2.14.1 & Same lineage & $+0.123$ & Byte containment & $-0.065$ \\
sdhash 4.0 & ssdeep 2.13 & Same lineage & $+0.123$ & Byte containment & $-0.065$ \\
sdhash 4.0 & ssdeeper nomax & Same lineage & $+0.122$ & Byte containment & $-0.066$ \\
sdhash 4.0 & ssdeep 2.14.1 & Direct descent & $+0.121$ & Content containment & $-0.097$ \\
sdhash 4.0 & ssdeep 2.13 & Direct descent & $+0.121$ & Content containment & $-0.097$ \\
sdhash 4.0 & ssdeeper nomax & Direct descent & $+0.120$ & Content containment & $-0.098$ \\
sdhash 4.0 & ssdeep 2.14.1 & Same lineage & $+0.123$ & Content containment & $-0.097$ \\
sdhash 4.0 & ssdeep 2.13 & Same lineage & $+0.123$ & Content containment & $-0.097$ \\
sdhash 4.0 & ssdeeper nomax & Same lineage & $+0.122$ & Content containment & $-0.098$ \\
sdhash 4.0 & ssdeep 2.14.1 & Direct descent & $+0.121$ & Byte resemblance & $-0.101$ \\
sdhash 4.0 & ssdeep 2.13 & Direct descent & $+0.121$ & Byte resemblance & $-0.101$ \\
sdhash 4.0 & ssdeeper nomax & Direct descent & $+0.120$ & Byte resemblance & $-0.102$ \\
sdhash 4.0 & ssdeep 2.14.1 & Same lineage & $+0.123$ & Byte resemblance & $-0.101$ \\
sdhash 4.0 & ssdeep 2.13 & Same lineage & $+0.123$ & Byte resemblance & $-0.101$ \\
sdhash 4.0 & ssdeeper nomax & Same lineage & $+0.122$ & Byte resemblance & $-0.102$ \\
\end{longtable}
 
\section{Results per mutation}

\begin{landscape}\setlength{\tabcolsep}{4pt}
\footnotesize
\begin{longtable}{llrccccccccccc}
\caption{Detection rate per mutation and level at FPR $10^{-3}$ (same lineage), eleven tools.}\label{tab:s_mutations_tpr}\\
\toprule
Mutation & Level & Pairs & ssdeep & ssd. 2.13 & nomax & 4b & TLSH & T. 3.4.0 & T. 3.4.4 & sdhash & mrsh-v2 & LZJD & FbHash-E \\
\midrule
\endfirsthead
\toprule
Mutation & Level & Pairs & ssdeep & ssd. 2.13 & nomax & 4b & TLSH & T. 3.4.0 & T. 3.4.4 & sdhash & mrsh-v2 & LZJD & FbHash-E \\
\midrule
\endhead
\bottomrule
\endfoot
Copy & 1 & 4,680 & 1.00 & 1.00 & 1.00 & 1.00 & 1.00 & 1.00 & 1.00 & 0.00 & 1.00 & 1.00 & 1.00 \\
Siblings &  & 14,040 & 0.28 & 0.28 & 0.30 & 0.38 & 0.18 & 0.18 & 0.18 & 0.00 & 0.69 & 0.29 & 0.47 \\
Prepend & 0.1 & 4,680 & 0.99 & 0.99 & 1.00 & 1.00 & 0.96 & 0.96 & 0.96 & 0.00 & 1.00 & 0.99 & 1.00 \\
Prepend & 1.0 & 4,680 & 0.75 & 0.75 & 0.83 & 0.96 & 0.00 & 0.00 & 0.00 & 0.00 & 1.00 & 0.00 & 0.87 \\
Prepend & 4.0 & 4,680 & 0.00 & 0.00 & 0.00 & 0.30 & 0.00 & 0.00 & 0.00 & 0.00 & 1.00 & 0.00 & 0.00 \\
Append & 0.1 & 4,680 & 0.99 & 0.99 & 1.00 & 1.00 & 0.96 & 0.96 & 0.96 & 0.00 & 1.00 & 1.00 & 1.00 \\
Append & 1.0 & 4,680 & 0.76 & 0.76 & 0.84 & 0.96 & 0.00 & 0.00 & 0.00 & 0.00 & 1.00 & 0.55 & 0.87 \\
Append & 4.0 & 4,680 & 0.00 & 0.00 & 0.00 & 0.33 & 0.00 & 0.00 & 0.00 & 0.00 & 1.00 & 0.00 & 0.00 \\
Random noise & 0.0001 & 4,680 & 0.74 & 0.74 & 0.75 & 0.93 & 1.00 & 1.00 & 1.00 & 0.00 & 1.00 & 1.00 & 1.00 \\
Random noise & 0.001 & 4,680 & 0.36 & 0.36 & 0.36 & 0.65 & 1.00 & 1.00 & 1.00 & 0.00 & 1.00 & 1.00 & 1.00 \\
Random noise & 0.01 & 4,680 & 0.03 & 0.03 & 0.04 & 0.24 & 1.00 & 1.00 & 1.00 & 0.00 & 0.02 & 1.00 & 1.00 \\
Random noise & 0.05 & 4,680 & 0.00 & 0.00 & 0.00 & 0.01 & 0.83 & 0.83 & 0.83 & 0.00 & 0.00 & 0.97 & 0.99 \\
Fragment & 0.01 & 4,557 & 0.00 & 0.00 & 0.00 & 0.00 & 0.00 & 0.00 & 0.00 & 0.00 & 0.43 & 0.00 & 0.01 \\
Fragment & 0.05 & 4,680 & 0.00 & 0.00 & 0.00 & 0.00 & 0.00 & 0.00 & 0.00 & 0.00 & 0.72 & 0.00 & 0.04 \\
Fragment & 0.1 & 4,680 & 0.00 & 0.00 & 0.00 & 0.02 & 0.00 & 0.00 & 0.00 & 0.00 & 0.84 & 0.00 & 0.13 \\
Fragment & 0.25 & 4,680 & 0.14 & 0.14 & 0.11 & 0.62 & 0.00 & 0.00 & 0.00 & 0.00 & 0.96 & 0.00 & 0.82 \\
Fragment & 0.5 & 4,680 & 0.89 & 0.89 & 0.89 & 0.97 & 0.00 & 0.00 & 0.00 & 0.00 & 0.99 & 0.38 & 0.99 \\
Embedding & 1.0 & 4,680 & 0.80 & 0.80 & 0.85 & 0.94 & 0.00 & 0.00 & 0.00 & 0.00 & 1.00 & 0.25 & 0.92 \\
Embedding & 4.0 & 4,680 & 0.08 & 0.08 & 0.05 & 0.34 & 0.00 & 0.00 & 0.00 & 0.00 & 1.00 & 0.01 & 0.23 \\
Embedding & 16.0 & 4,680 & 0.01 & 0.01 & 0.01 & 0.02 & 0.00 & 0.00 & 0.00 & 0.00 & 1.00 & 0.00 & 0.02 \\
Insertion & 0.01 & 4,680 & 1.00 & 1.00 & 1.00 & 1.00 & 1.00 & 1.00 & 1.00 & 0.00 & 1.00 & 1.00 & 1.00 \\
Insertion & 0.1 & 4,680 & 0.99 & 0.99 & 0.99 & 1.00 & 0.96 & 0.96 & 0.96 & 0.00 & 1.00 & 1.00 & 1.00 \\
Insertion & 0.5 & 4,680 & 0.88 & 0.88 & 0.92 & 0.98 & 0.10 & 0.10 & 0.10 & 0.00 & 1.00 & 0.67 & 0.96 \\
Block permutation & 2 & 4,680 & 0.99 & 0.99 & 0.98 & 1.00 & 1.00 & 1.00 & 1.00 & 0.00 & 1.00 & 1.00 & 1.00 \\
Block permutation & 8 & 4,680 & 0.98 & 0.98 & 0.98 & 0.99 & 1.00 & 1.00 & 1.00 & 0.00 & 1.00 & 1.00 & 1.00 \\
Block permutation & 32 & 4,680 & 0.51 & 0.51 & 0.59 & 0.71 & 1.00 & 1.00 & 1.00 & 0.00 & 0.98 & 1.00 & 1.00 \\
Deletion & 0.01 & 4,680 & 1.00 & 1.00 & 1.00 & 1.00 & 1.00 & 1.00 & 1.00 & 0.00 & 1.00 & 1.00 & 1.00 \\
Deletion & 0.1 & 4,680 & 0.99 & 0.99 & 1.00 & 1.00 & 0.99 & 0.99 & 0.99 & 0.00 & 1.00 & 1.00 & 1.00 \\
Deletion & 0.5 & 4,680 & 0.82 & 0.82 & 0.83 & 0.99 & 0.00 & 0.00 & 0.00 & 0.00 & 1.00 & 0.66 & 1.00 \\
Truncation (start) & 0.1 & 4,680 & 1.00 & 1.00 & 1.00 & 1.00 & 0.95 & 0.95 & 0.95 & 0.00 & 1.00 & 1.00 & 1.00 \\
Truncation (start) & 0.3 & 4,680 & 0.97 & 0.97 & 0.97 & 0.99 & 0.25 & 0.25 & 0.25 & 0.00 & 1.00 & 0.87 & 1.00 \\
Truncation (start) & 0.5 & 4,680 & 0.82 & 0.82 & 0.85 & 0.96 & 0.00 & 0.00 & 0.00 & 0.00 & 0.99 & 0.24 & 0.99 \\
Truncation (start) & 0.7 & 4,680 & 0.21 & 0.21 & 0.23 & 0.79 & 0.00 & 0.00 & 0.00 & 0.00 & 0.95 & 0.01 & 0.89 \\
Truncation (start) & 0.9 & 4,680 & 0.00 & 0.00 & 0.00 & 0.01 & 0.00 & 0.00 & 0.00 & 0.00 & 0.80 & 0.00 & 0.12 \\
Truncation (end) & 0.1 & 4,680 & 1.00 & 1.00 & 1.00 & 1.00 & 0.95 & 0.95 & 0.95 & 0.00 & 1.00 & 1.00 & 1.00 \\
Truncation (end) & 0.3 & 4,680 & 1.00 & 1.00 & 0.99 & 1.00 & 0.24 & 0.24 & 0.24 & 0.00 & 1.00 & 1.00 & 1.00 \\
Truncation (end) & 0.5 & 4,680 & 0.93 & 0.93 & 0.92 & 0.99 & 0.00 & 0.00 & 0.00 & 0.00 & 1.00 & 1.00 & 1.00 \\
Truncation (end) & 0.7 & 4,680 & 0.39 & 0.39 & 0.34 & 0.89 & 0.00 & 0.00 & 0.00 & 0.00 & 0.98 & 0.16 & 0.98 \\
Truncation (end) & 0.9 & 4,680 & 0.02 & 0.02 & 0.01 & 0.04 & 0.00 & 0.00 & 0.00 & 0.00 & 0.86 & 0.00 & 0.13 \\
Office edit & 0.01 & 670 & 0.52 & 0.52 & 0.54 & 0.57 & 0.46 & 0.46 & 0.46 & 0.00 & 0.57 & 0.56 & 0.47 \\
Office edit & 0.05 & 710 & 0.51 & 0.51 & 0.53 & 0.56 & 0.45 & 0.45 & 0.45 & 0.00 & 0.55 & 0.55 & 0.45 \\
Office edit & 0.2 & 718 & 0.51 & 0.51 & 0.53 & 0.55 & 0.44 & 0.44 & 0.44 & 0.00 & 0.56 & 0.53 & 0.45 \\
Text edit & 0.01 & 1,197 & 0.88 & 0.88 & 0.89 & 0.97 & 1.00 & 1.00 & 1.00 & 0.00 & 1.00 & 1.00 & 1.00 \\
Text edit & 0.05 & 1,197 & 0.69 & 0.69 & 0.69 & 0.89 & 0.98 & 0.98 & 0.98 & 0.00 & 0.99 & 1.00 & 1.00 \\
Text edit & 0.2 & 1,197 & 0.35 & 0.35 & 0.38 & 0.72 & 0.87 & 0.87 & 0.87 & 0.00 & 0.81 & 0.99 & 1.00 \\
gzip wrapping & 1 & 4,680 & 0.09 & 0.09 & 0.10 & 0.14 & 0.09 & 0.09 & 0.09 & 0.00 & 0.25 & 0.16 & 0.16 \\
ZIP wrapping & 0 & 4,680 & 0.09 & 0.09 & 0.10 & 0.14 & 0.09 & 0.09 & 0.09 & 0.00 & 0.25 & 0.16 & 0.16 \\
ZIP wrapping & 1 & 4,680 & 1.00 & 1.00 & 1.00 & 1.00 & 1.00 & 1.00 & 1.00 & 0.00 & 1.00 & 1.00 & 1.00 \\
Image crop & 0.1 & 540 & 0.00 & 0.00 & 0.00 & 0.00 & 0.02 & 0.02 & 0.02 & 0.00 & 0.00 & 0.00 & 0.00 \\
Image crop & 0.3 & 540 & 0.00 & 0.00 & 0.00 & 0.00 & 0.00 & 0.00 & 0.00 & 0.00 & 0.00 & 0.00 & 0.00 \\
Image recompression & 50 & 360 & 0.00 & 0.00 & 0.00 & 0.00 & 0.00 & 0.00 & 0.00 & 0.00 & 0.00 & 0.00 & 0.00 \\
Image recompression & 75 & 360 & 0.00 & 0.00 & 0.00 & 0.00 & 0.00 & 0.00 & 0.00 & 0.00 & 0.00 & 0.00 & 0.00 \\
Image recompression & 90 & 360 & 0.00 & 0.00 & 0.00 & 0.00 & 0.03 & 0.03 & 0.03 & 0.00 & 0.00 & 0.00 & 0.00 \\
Image resize & 0.5 & 540 & 0.00 & 0.00 & 0.00 & 0.00 & 0.00 & 0.00 & 0.00 & 0.00 & 0.00 & 0.00 & 0.00 \\
Image resize & 0.9 & 540 & 0.00 & 0.00 & 0.00 & 0.00 & 0.02 & 0.02 & 0.02 & 0.00 & 0.00 & 0.00 & 0.00 \\
JPEG comment & 64 & 180 & 1.00 & 1.00 & 1.00 & 1.00 & 1.00 & 1.00 & 1.00 & 0.00 & 1.00 & 1.00 & 1.00 \\
JPEG comment & 4096 & 180 & 1.00 & 1.00 & 1.00 & 1.00 & 0.93 & 0.93 & 0.93 & 0.00 & 1.00 & 1.00 & 1.00 \\
JPEG EXIF date & 1 & 26 & 1.00 & 1.00 & 1.00 & 1.00 & 1.00 & 1.00 & 1.00 & 0.00 & 1.00 & 1.00 & 1.00 \\
Office metadata & 1 & 720 & 0.52 & 0.52 & 0.54 & 0.57 & 0.51 & 0.51 & 0.51 & 0.00 & 0.58 & 0.56 & 0.49 \\
PDF incremental update & 1 & 103 & 1.00 & 1.00 & 1.00 & 1.00 & 1.00 & 1.00 & 1.00 & 0.00 & 1.00 & 1.00 & 1.00 \\
ZIP recompression & 1 & 1,080 & 0.49 & 0.49 & 0.52 & 0.53 & 0.46 & 0.46 & 0.46 & 0.00 & 0.67 & 0.50 & 0.39 \\
ZIP recompression & 9 & 1,080 & 0.59 & 0.59 & 0.62 & 0.62 & 0.50 & 0.50 & 0.50 & 0.00 & 0.67 & 0.61 & 0.46 \\
LibreOffice re-save & 1 & 1,410 & 0.10 & 0.10 & 0.11 & 0.12 & 0.03 & 0.03 & 0.03 & 0.00 & 0.23 & 0.19 & 0.33 \\
\end{longtable}
 \begin{longtable}{llrccccccccccc}
\caption{AUC of the versions of each mutation and level against all unrelated pairs, eleven tools.}\label{tab:s_mutations_auc}\\
\toprule
Mutation & Level & Pairs & ssdeep & ssd. 2.13 & nomax & 4b & TLSH & T. 3.4.0 & T. 3.4.4 & sdhash & mrsh-v2 & LZJD & FbHash-E \\
\midrule
\endfirsthead
\toprule
Mutation & Level & Pairs & ssdeep & ssd. 2.13 & nomax & 4b & TLSH & T. 3.4.0 & T. 3.4.4 & sdhash & mrsh-v2 & LZJD & FbHash-E \\
\midrule
\endhead
\bottomrule
\endfoot
Copy & 1 & 4,680 & 1.00 & 1.00 & 1.00 & 1.00 & 1.00 & 1.00 & 1.00 & 0.99 & 1.00 & 1.00 & 1.00 \\
Siblings &  & 14,040 & 0.65 & 0.65 & 0.65 & 0.74 & 0.77 & 0.77 & 0.77 & 0.80 & 0.85 & 0.83 & 0.92 \\
Prepend & 0.1 & 4,680 & 1.00 & 1.00 & 1.00 & 1.00 & 1.00 & 1.00 & 1.00 & 0.97 & 1.00 & 1.00 & 1.00 \\
Prepend & 1.0 & 4,680 & 0.88 & 0.88 & 0.92 & 0.98 & 0.98 & 0.98 & 0.98 & 0.97 & 1.00 & 0.96 & 1.00 \\
Prepend & 4.0 & 4,680 & 0.50 & 0.50 & 0.50 & 0.75 & 0.80 & 0.80 & 0.80 & 0.97 & 1.00 & 0.78 & 1.00 \\
Append & 0.1 & 4,680 & 1.00 & 1.00 & 1.00 & 1.00 & 1.00 & 1.00 & 1.00 & 0.99 & 1.00 & 1.00 & 1.00 \\
Append & 1.0 & 4,680 & 0.88 & 0.88 & 0.92 & 0.98 & 0.98 & 0.98 & 0.98 & 0.99 & 1.00 & 0.99 & 1.00 \\
Append & 4.0 & 4,680 & 0.50 & 0.50 & 0.50 & 0.76 & 0.80 & 0.80 & 0.80 & 0.99 & 1.00 & 0.87 & 1.00 \\
Random noise & 0.0001 & 4,680 & 0.87 & 0.87 & 0.87 & 1.00 & 1.00 & 1.00 & 1.00 & 0.99 & 1.00 & 1.00 & 1.00 \\
Random noise & 0.001 & 4,680 & 0.68 & 0.68 & 0.68 & 0.98 & 1.00 & 1.00 & 1.00 & 0.98 & 1.00 & 1.00 & 1.00 \\
Random noise & 0.01 & 4,680 & 0.51 & 0.51 & 0.52 & 0.94 & 1.00 & 1.00 & 1.00 & 0.92 & 0.54 & 1.00 & 1.00 \\
Random noise & 0.05 & 4,680 & 0.50 & 0.50 & 0.50 & 0.89 & 1.00 & 1.00 & 1.00 & 0.37 & 0.50 & 1.00 & 1.00 \\
Fragment & 0.01 & 4,557 & 0.50 & 0.50 & 0.50 & 0.22 & 0.20 & 0.13 & 0.13 & 0.48 & 0.71 & 0.31 & 0.95 \\
Fragment & 0.05 & 4,680 & 0.50 & 0.50 & 0.50 & 0.23 & 0.39 & 0.38 & 0.38 & 0.78 & 0.86 & 0.60 & 0.98 \\
Fragment & 0.1 & 4,680 & 0.50 & 0.50 & 0.50 & 0.44 & 0.54 & 0.54 & 0.54 & 0.89 & 0.92 & 0.77 & 0.99 \\
Fragment & 0.25 & 4,680 & 0.57 & 0.57 & 0.56 & 0.92 & 0.82 & 0.82 & 0.82 & 0.96 & 0.98 & 0.94 & 1.00 \\
Fragment & 0.5 & 4,680 & 0.95 & 0.95 & 0.95 & 0.99 & 0.97 & 0.97 & 0.97 & 0.97 & 1.00 & 0.99 & 1.00 \\
Embedding & 1.0 & 4,680 & 0.91 & 0.91 & 0.92 & 0.98 & 0.92 & 0.92 & 0.92 & 0.97 & 1.00 & 0.98 & 1.00 \\
Embedding & 4.0 & 4,680 & 0.54 & 0.54 & 0.52 & 0.78 & 0.67 & 0.67 & 0.67 & 0.97 & 1.00 & 0.84 & 1.00 \\
Embedding & 16.0 & 4,680 & 0.50 & 0.50 & 0.50 & 0.27 & 0.35 & 0.35 & 0.35 & 0.97 & 1.00 & 0.56 & 0.99 \\
Insertion & 0.01 & 4,680 & 1.00 & 1.00 & 1.00 & 1.00 & 1.00 & 1.00 & 1.00 & 0.98 & 1.00 & 1.00 & 1.00 \\
Insertion & 0.1 & 4,680 & 0.99 & 0.99 & 1.00 & 1.00 & 1.00 & 1.00 & 1.00 & 0.97 & 1.00 & 1.00 & 1.00 \\
Insertion & 0.5 & 4,680 & 0.94 & 0.94 & 0.96 & 0.99 & 0.99 & 0.99 & 0.99 & 0.97 & 1.00 & 1.00 & 1.00 \\
Block permutation & 2 & 4,680 & 1.00 & 1.00 & 0.99 & 1.00 & 1.00 & 1.00 & 1.00 & 0.97 & 1.00 & 1.00 & 1.00 \\
Block permutation & 8 & 4,680 & 1.00 & 1.00 & 0.99 & 1.00 & 1.00 & 1.00 & 1.00 & 0.97 & 1.00 & 1.00 & 1.00 \\
Block permutation & 32 & 4,680 & 0.79 & 0.79 & 0.80 & 1.00 & 1.00 & 1.00 & 1.00 & 0.95 & 0.99 & 1.00 & 1.00 \\
Deletion & 0.01 & 4,680 & 1.00 & 1.00 & 1.00 & 1.00 & 1.00 & 1.00 & 1.00 & 0.98 & 1.00 & 1.00 & 1.00 \\
Deletion & 0.1 & 4,680 & 1.00 & 1.00 & 1.00 & 1.00 & 1.00 & 1.00 & 1.00 & 0.98 & 1.00 & 1.00 & 1.00 \\
Deletion & 0.5 & 4,680 & 0.91 & 0.91 & 0.92 & 1.00 & 0.98 & 0.98 & 0.98 & 0.97 & 1.00 & 1.00 & 1.00 \\
Truncation (start) & 0.1 & 4,680 & 1.00 & 1.00 & 1.00 & 1.00 & 1.00 & 1.00 & 1.00 & 0.97 & 1.00 & 1.00 & 1.00 \\
Truncation (start) & 0.3 & 4,680 & 0.99 & 0.99 & 0.98 & 1.00 & 0.99 & 0.99 & 0.99 & 0.97 & 1.00 & 1.00 & 1.00 \\
Truncation (start) & 0.5 & 4,680 & 0.92 & 0.92 & 0.92 & 0.99 & 0.97 & 0.97 & 0.97 & 0.97 & 0.99 & 0.99 & 1.00 \\
Truncation (start) & 0.7 & 4,680 & 0.62 & 0.62 & 0.62 & 0.94 & 0.87 & 0.87 & 0.87 & 0.97 & 0.97 & 0.95 & 1.00 \\
Truncation (start) & 0.9 & 4,680 & 0.50 & 0.50 & 0.50 & 0.40 & 0.54 & 0.54 & 0.54 & 0.89 & 0.90 & 0.73 & 1.00 \\
Truncation (end) & 0.1 & 4,680 & 1.00 & 1.00 & 1.00 & 1.00 & 1.00 & 1.00 & 1.00 & 0.99 & 1.00 & 1.00 & 1.00 \\
Truncation (end) & 0.3 & 4,680 & 1.00 & 1.00 & 1.00 & 1.00 & 0.99 & 0.99 & 0.99 & 0.99 & 1.00 & 1.00 & 1.00 \\
Truncation (end) & 0.5 & 4,680 & 0.97 & 0.97 & 0.96 & 1.00 & 0.97 & 0.97 & 0.97 & 0.99 & 1.00 & 1.00 & 1.00 \\
Truncation (end) & 0.7 & 4,680 & 0.70 & 0.70 & 0.67 & 0.98 & 0.86 & 0.86 & 0.86 & 0.99 & 0.99 & 0.99 & 1.00 \\
Truncation (end) & 0.9 & 4,680 & 0.51 & 0.51 & 0.51 & 0.46 & 0.53 & 0.53 & 0.53 & 0.91 & 0.93 & 0.84 & 1.00 \\
Office edit & 0.01 & 670 & 0.77 & 0.77 & 0.77 & 0.95 & 0.99 & 0.99 & 0.99 & 0.74 & 0.83 & 0.97 & 0.92 \\
Office edit & 0.05 & 710 & 0.76 & 0.76 & 0.76 & 0.95 & 0.99 & 0.99 & 0.99 & 0.73 & 0.82 & 0.97 & 0.92 \\
Office edit & 0.2 & 718 & 0.76 & 0.76 & 0.76 & 0.95 & 0.99 & 0.99 & 0.99 & 0.73 & 0.82 & 0.97 & 0.92 \\
Text edit & 0.01 & 1,197 & 0.94 & 0.94 & 0.94 & 1.00 & 1.00 & 1.00 & 1.00 & 0.99 & 1.00 & 1.00 & 1.00 \\
Text edit & 0.05 & 1,197 & 0.85 & 0.85 & 0.84 & 0.99 & 1.00 & 1.00 & 1.00 & 0.98 & 1.00 & 1.00 & 1.00 \\
Text edit & 0.2 & 1,197 & 0.68 & 0.68 & 0.69 & 0.98 & 1.00 & 1.00 & 1.00 & 0.96 & 0.95 & 1.00 & 1.00 \\
gzip wrapping & 1 & 4,680 & 0.55 & 0.55 & 0.55 & 0.81 & 0.76 & 0.76 & 0.76 & 0.53 & 0.65 & 0.73 & 0.55 \\
ZIP wrapping & 0 & 4,680 & 0.55 & 0.55 & 0.55 & 0.81 & 0.76 & 0.76 & 0.76 & 0.53 & 0.65 & 0.73 & 0.56 \\
ZIP wrapping & 1 & 4,680 & 1.00 & 1.00 & 1.00 & 1.00 & 1.00 & 1.00 & 1.00 & 0.99 & 1.00 & 1.00 & 1.00 \\
Image crop & 0.1 & 540 & 0.50 & 0.50 & 0.50 & 0.85 & 0.92 & 0.92 & 0.92 & 0.26 & 0.50 & 0.91 & 0.44 \\
Image crop & 0.3 & 540 & 0.50 & 0.50 & 0.50 & 0.80 & 0.85 & 0.85 & 0.85 & 0.25 & 0.50 & 0.86 & 0.45 \\
Image recompression & 50 & 360 & 0.50 & 0.50 & 0.50 & 0.81 & 0.88 & 0.88 & 0.88 & 0.25 & 0.50 & 0.89 & 0.45 \\
Image recompression & 75 & 360 & 0.50 & 0.50 & 0.50 & 0.83 & 0.92 & 0.92 & 0.92 & 0.26 & 0.50 & 0.91 & 0.46 \\
Image recompression & 90 & 360 & 0.50 & 0.50 & 0.50 & 0.85 & 0.92 & 0.92 & 0.92 & 0.26 & 0.50 & 0.91 & 0.42 \\
Image resize & 0.5 & 540 & 0.50 & 0.50 & 0.50 & 0.69 & 0.69 & 0.69 & 0.69 & 0.27 & 0.50 & 0.80 & 0.49 \\
Image resize & 0.9 & 540 & 0.50 & 0.50 & 0.50 & 0.82 & 0.89 & 0.89 & 0.89 & 0.26 & 0.50 & 0.90 & 0.44 \\
JPEG comment & 64 & 180 & 1.00 & 1.00 & 1.00 & 1.00 & 1.00 & 1.00 & 1.00 & 0.99 & 1.00 & 1.00 & 1.00 \\
JPEG comment & 4096 & 180 & 1.00 & 1.00 & 1.00 & 1.00 & 1.00 & 1.00 & 1.00 & 0.95 & 1.00 & 1.00 & 1.00 \\
JPEG EXIF date & 1 & 26 & 1.00 & 1.00 & 1.00 & 1.00 & 1.00 & 1.00 & 1.00 & 0.99 & 1.00 & 1.00 & 1.00 \\
Office metadata & 1 & 720 & 0.77 & 0.77 & 0.77 & 0.95 & 0.99 & 0.99 & 0.99 & 0.74 & 0.83 & 0.97 & 0.92 \\
PDF incremental update & 1 & 103 & 1.00 & 1.00 & 1.00 & 1.00 & 1.00 & 1.00 & 1.00 & 0.99 & 1.00 & 1.00 & 1.00 \\
ZIP recompression & 1 & 1,080 & 0.77 & 0.77 & 0.76 & 0.96 & 0.99 & 0.99 & 0.99 & 0.83 & 0.89 & 0.98 & 0.96 \\
ZIP recompression & 9 & 1,080 & 0.81 & 0.81 & 0.81 & 0.96 & 0.99 & 0.99 & 0.99 & 0.79 & 0.87 & 0.98 & 0.95 \\
LibreOffice re-save & 1 & 1,410 & 0.56 & 0.56 & 0.55 & 0.85 & 0.91 & 0.91 & 0.91 & 0.62 & 0.64 & 0.94 & 0.88 \\
\end{longtable}
 \end{landscape}

\section{Versions not produced}

\small
\begin{longtable}{lr}
\caption{Versions not produced: the mutation did not apply to the file or yielded fewer than 64 bytes (all levels).}\label{tab:s_ecartees}\\
\toprule
Mutation & Versions not produced \\
\midrule
\endfirsthead
\toprule
Mutation & Versions not produced \\
\midrule
\endhead
\bottomrule
\endfoot
Office edit & 62 \\
Text edit & 111 \\
Fragment & 123 \\
JPEG EXIF date & 154 \\
PDF incremental update & 77 \\
LibreOffice re-save & 1,254 \\
\end{longtable}

\end{document}